\documentclass[lettersize,journal]{IEEEtran}

\usepackage[letterpaper,left=0.625in,right=0.625in,top=0.7in,bottom=0.97in]{geometry}

\usepackage{cite}
\usepackage{amsfonts,latexsym,amssymb}
\usepackage{amsmath,amsthm}
\usepackage{graphicx}
\usepackage[caption=false,font=scriptsize]{subfig}
\usepackage[linesnumbered, ruled]{algorithm2e}
\SetAlgoNlRelativeSize{-2}
\SetAlCapSkip{0.5em}
\usepackage{graphics}
\usepackage{enumerate}
\usepackage{epsfig}
\usepackage{cases}
\usepackage{color}
\usepackage{url}
\usepackage{bm}
\usepackage{dsfont}
\usepackage{multirow}
\usepackage{booktabs}
\usepackage{array}
\newcolumntype{L}[1]{%
  >{\raggedright\arraybackslash}m{#1}%
}
\newcolumntype{C}[1]{%
  >{\centering\arraybackslash}m{#1}%
}

\usepackage{flushend}
\usepackage{graphicx}
\usepackage{caption} 
\usepackage{mathrsfs}
\usepackage[hidelinks]{hyperref}

\newtheorem{proposition}{Proposition}
\newtheorem{theorem}{Theorem}
\newtheorem{corollary}{Corollary}
\theoremstyle{definition}

\def\BibTeX{{\rm B\kern-.05em{\sc i\kern-.025em b}\kern-.08em
    T\kern-.1667em\lower.7ex\hbox{E}\kern-.125emX}}

\IEEEoverridecommandlockouts
\begin{document}




\title{Bias-Aware Joint Optimization of Task Processing and Synchronization in Task-Driven Cognitive Digital Twins}

\author{An Li, Zhen Li, Haoran Gao and Jun~Cai,~\IEEEmembership{Senior~Member,~IEEE}
    \thanks{An Li, Zhen Li, Haoran Gao and Jun Cai (corresponding author) are with the Department of Electrical and Computer Engineering, Concordia University, Montreal, QC, H3G 1M8, Canada. (Email: an.li@mail.concordia.ca, zhen.li@concordia.ca, haoran.gao@mail.concordia.ca, jun.cai@concordia.ca).}
}

\IEEEtitleabstractindextext{%
\begin{abstract}
Cognitive digital twins (CDTs) support complex task execution by integrating semantic communication, digital twin (DT) state representation, knowledge retrieval, and contextual reasoning. 
In this paper, we study the joint optimization of task processing and synchronization between a physical twin (PT) and its DT in a task-driven CDT over an end--edge--cloud system.
Each task is processed through semantic extraction and reconstruction, knowledge retrieval, and DT-aware candidate re-ranking, where the semantic extraction coefficient, retrieval intensity, and candidate-set size determine the quality--delay--energy tradeoff.
Meanwhile, the inferred instruction is reused for DT state updating, so that task-processing reliability affects PT--DT bias evolution, while the accumulated bias and synchronization decisions influence subsequent task-processing quality.
To characterize this coupling, we establish a reliability-driven PT--DT bias evolution model and derive a conservative lower bound on the conditional expected bias-aware inference-quality surrogate.
We then formulate a long-term utility maximization problem that jointly optimizes task-processing and synchronization decisions under delay, quality, and long-term average energy constraints.
To address the resulting mixed-integer, non-convex, and temporally coupled problem, we develop a Lyapunov-guided factorized policy-learning framework based on a queue-aware Markov decision process (QA-MDP), avoiding explicit enumeration of the complete joint action space.
Simulations show that the proposed mechanism achieves a better quality–delay tradeoff than DT and exhaustive-retrieval human digital twin (HDT) baselines while approaching their quality under relaxed resource configurations.
\end{abstract}

 }

\maketitle

\IEEEdisplaynontitleabstractindextext

\section{Introduction}
Cognitive digital twins (CDTs) extend conventional digital twins (DTs) beyond synchronized virtual representations of physical twins (PTs) by incorporating cognitive capabilities, including semantic interpretation, knowledge representation, contextual reasoning, learning, and decision-making~\cite{liu2025survey,d2024knowledge}.
In our previous work, a four-layer closed-loop CDT architecture integrates task-relevant semantic information, the current DT state, task-relevant knowledge, reasoning modules, and execution feedback through cross-layer interactions~\cite{11716540}.
In the considered CDT operation, a PT-generated task is processed through semantic extraction and reconstruction, knowledge retrieval, and DT-aware candidate re-ranking, which uses the current DT state as contextual information to select an actionable instruction for PT execution.

However, the inference reliability and resource cost of such task processing depend on how processing effort is allocated across its stages.
Specifically, the semantic extraction coefficient determines how much task-relevant semantic information is retained, the retrieval intensity controls how broadly the knowledge base is searched, and the candidate-set size determines how many retrieved candidates are downloaded and evaluated through DT-aware candidate re-ranking.
Increasing these task-processing efforts can improve inference reliability through higher semantic reconstruction accuracy, broader retrieval coverage, and more extensive DT-aware candidate re-ranking, while increasing the overhead of communication, knowledge retrieval, candidate downloading, and re-ranking.
This creates an inherent tradeoff between inference reliability and the associated delay and energy consumption, making coordinated control of the task-processing decisions essential under limited system resources.

Beyond serving as the output for current PT task execution, an inferred instruction also contains information relevant to the resulting PT state evolution.
This motivates reusing each inferred instruction as an input to update the DT state, forming a task-driven DT update.
This task-driven DT update reduces the reliance on costly direct PT--DT synchronization, but its fidelity depends on the reliability of task inference and the stochastic update outcome.
An unreliable inference output may introduce PT--DT bias that persists and accumulates through subsequent task-driven updates.
For subsequent tasks, the updated DT state provides contextual information for evaluating retrieved candidates.
Accumulated PT--DT bias may therefore lead to the selection of candidates that are relevant to the query but inconsistent with the actual PT context, thereby degrading task inference.
These interactions create a bidirectional coupling: task-processing reliability shapes PT--DT bias through task-driven updates, while the evolving bias influences subsequent task processing.
Direct PT--DT synchronization can correct this bias by refreshing the DT state with newly acquired PT state information.
However, synchronization incurs immediate delay and energy costs, whereas its corrective benefit is realized through improved inference in subsequent tasks.
This creates a temporal tradeoff between immediate synchronization overhead and future inference quality.

This bidirectional and temporal coupling raises the central research problem: How should task processing and PT--DT synchronization be jointly optimized in a task-driven CDT, where task-processing decisions affect the reliability of the inferred instruction reused for DT updating, while the resulting PT--DT bias and synchronization decisions reshape the quality and cost of future task processing?
Existing studies on semantic communication and task processing optimize task-level information delivery or inference performance~\cite{11361155,11207682}, but generally do not consider reusing inference outputs for DT updating and the resulting effect on future DT state evolution.
Knowledge retrieval and retrieval-augmented generation (RAG) methods for DT and CDT applications improve the relevance of retrieved information to the current task~\cite{shi2025enhancing,11144098}, but do not account for how accumulated PT--DT bias affects future candidate evaluation.
DT synchronization and resource allocation studies maintain PT--DT consistency and optimize the associated communication and computation resources~\cite{11088075,10891537,10906634}, but typically treat synchronization as a state-maintenance problem without jointly considering DT evolution driven by task-processing reliability and the delayed benefit of synchronization.
Consequently, the joint optimization of task processing and PT--DT synchronization under task-driven DT updates, reliability-driven bias accumulation, and delayed synchronization benefits remains largely unexplored.

Addressing this problem requires overcoming three key challenges.
\begin{enumerate}
    \item The actual PT state is not continuously available at the edge, whereas the true quality of the DT-aware inference output ultimately depends on that state.
    Consequently, the instantaneous PT--DT bias and its effect on inference quality cannot be directly observed.
    Moreover, PT--DT bias evolves with inference reliability and stochastic outcomes of task-driven updates, complicating the construction of an inference quality metric for online optimization.
    
    \item Across successive tasks, task processing and synchronization consume energy, while current decisions influence the PT--DT bias inherited by future tasks.
    Direct synchronization incurs immediate delay and energy costs but improves subsequent inference by resetting the PT--DT bias, so a myopic policy cannot capture its future quality benefit or ensure compliance with the long-term average energy constraint.
    
    \item 
    Since task-processing and synchronization decisions are coupled both within each task through inference quality, delay, and energy consumption, and across tasks through PT--DT bias evolution, they must be coordinated in an online manner under time-varying task and system conditions.
    Moreover, these decisions are heterogeneous, involving both discrete selections and a continuous semantic extraction coefficient, and the inference quality function is highly non-convex.
    These characteristics, together with the absence of explicit models of future task characteristics and PT state evolution, make adaptive online coordination challenging.
\end{enumerate}

To address these challenges, we develop a task-driven CDT operation mechanism for an end--edge--cloud system with a hybrid DT update mechanism that combines task-driven updates with intermittent direct PT--DT synchronization.
We model reliability-driven PT--DT bias evolution and derive an upper bound on the conditional expected PT--DT bias, which yields a conservative lower bound on the conditional expected inference-quality surrogate. 
Based on this quality bound, we formulate a long-term utility maximization problem that balances inference quality and system delay under a long-term average energy constraint.
We employ Lyapunov optimization to handle this constraint and formulate the resulting sequential control problem as a queue-aware Markov decision process (QA-MDP), which is solved online using a factorized policy-learning framework.
The main contributions of this paper are summarized as follows:

\begin{itemize}
    \item 
    We develop a closed-loop task-driven CDT operation mechanism that establishes the bidirectional coupling between task processing and DT maintenance, enabling their joint optimization.
    Each inferred instruction serves both as the current task output and as the input to the task-driven DT update, while intermittent synchronization corrects accumulated PT--DT bias.

    \item 
    We establish a reliability-driven recursive PT--DT bias evolution model that separates historical bias propagation from newly introduced mismatch, with both components depending on task-processing reliability. 
    Based on this model, we construct a conservative bias-aware inference-quality surrogate, linking semantic reconstruction, DT-aware re-ranking, and PT--DT bias.

    \item 
    We formulate a bias-aware joint optimization problem for task processing and synchronization, jointly selecting the semantic extraction coefficient, retrieval intensity, candidate-set size, and synchronization decision.
    We develop a Lyapunov-guided factorized proximal policy optimization (LGF-PPO) framework to solve the resulting mixed-integer, non-convex, temporally coupled online problem.
    Its factorized policy generates the action components through separate branches, while all branch parameters are jointly optimized using a common learning objective, avoiding explicit enumeration of the complete joint action space.
\end{itemize}
The remainder of this paper is organized as follows. 
Section II reviews the related work. 
The end--edge--cloud CDT architecture and system model are presented in Section III, followed in Section IV by models of semantic reconstruction accuracy, DT-aware candidate re-ranking, reliability-driven PT--DT bias evolution, and bias-aware inference-quality surrogate.
Section V formulates the long-term utility maximization problem and introduces the factorized policy-learning framework. 
Numerical results are reported in Section VI, with concluding remarks provided in Section VII.

\section{Related Work}
Various operation mechanisms have been developed for DTs, HDTs, and CDTs to support online task processing and operational decision-making.
For DT-assisted operation, the work in~\cite{11359989} employed soft actor-critic learning to jointly optimize task offloading and resource allocation, thereby reducing long-term service delay in vehicular networks.
The human digital twin (HDT) framework in~\cite{you2025human} integrated real-time fatigue estimation with human--robot task allocation to reduce worker fatigue in collaborative assembly.
The CDT framework in~\cite{zhang2026cognitive} integrated multimodal perception, knowledge graphs, hierarchical reasoning, and federated learning to improve real-time prediction and decision-making in dynamic industrial environments.
Despite these advances, existing DT, HDT, and CDT operation mechanisms primarily use observed or estimated DT states to support task execution and decision-making, without explicitly considering how task-processing outcomes drive subsequent DT state evolution.
Consequently, the feedback between task-processing decisions and DT-state maintenance remains insufficiently characterized.

Owing to its ability to extract and transmit task-relevant information rather than raw data, semantic communication has been widely investigated in resource-constrained scenarios to improve transmission efficiency. 
The semantic-aware updating scheme in~\cite{long2025lyapunov} minimized time-averaged semantic-aware age of information by balancing information freshness and semantic value.
The work in~\cite{11622836} proposed a multimodal semantic vehicular edge-computing architecture that adaptively selects sensing data and transforms data modalities, while combining semantic compression with generative enhancement to reduce bandwidth consumption and preserve perception accuracy.
Furthermore, the UAV-assisted DT synchronization framework in~\cite{10530992} employed tiny machine learning models for semantic extraction and recovery to reduce synchronization traffic and time-averaged latency.
These studies primarily optimize semantic information delivery and task-level performance under communication and computation constraints.
However, they generally treat task-processing outcomes as terminal outputs, without considering how the reliability of these outcomes influences subsequent DT updates and future task-processing performance.
Therefore, the long-term implications of semantic task-processing decisions for DT-state evolution remain insufficiently explored.

Beyond semantic information delivery, existing studies have investigated DT state maintenance through direct PT--DT synchronization and prediction-based updates.
To accommodate user mobility, the authors in~\cite{10680286} developed a two-timescale framework that coordinates frequent DT synchronization with less frequent DT migration and jointly allocates communication and computation resources to minimize long-term energy consumption while limiting synchronization failures.
In~\cite{10906634}, the authors optimized DT synchronization through sensing-device scheduling and resource allocation to minimize the long-term mismatch between physical and virtual states.
The similarity-driven strategy in~\cite{11219041} maintained DT state estimates between full synchronizations by dynamically switching between short- and long-term prediction models, reducing the synchronization frequency while preserving prediction accuracy.
Similarly, the prediction-enhanced HDT framework in~\cite{10804637} updated the DT state using predicted PT states and used newly received PT data to correct these predictions.
Nevertheless, existing DT state-maintenance approaches rely on newly acquired PT states or dedicated prediction models, without characterizing PT--DT bias evolution under task-driven DT updates or accounting for the delayed benefit of synchronization for subsequent inference.

Knowledge retrieval mechanisms, including approximate nearest neighbor (ANN) search, have been incorporated into RAG systems to retrieve structured asset knowledge represented using Asset Administration Shell models~\cite{shi2025enhancing}, historical sensing data for virtual data generation~\cite{10795863}, and semantically grounded descriptions of DT states, faults, and corrective actions~\cite{erfani2026large}.
The retrieved knowledge augments large language model prompts for question answering, virtual data generation, and control decision-making, respectively.
However, existing studies on knowledge retrieval and RAG do not explicitly consider whether the retrieved DT-side context remains aligned with the current PT state, leaving the impact of PT--DT bias on retrieval reliability and subsequent retrieval-augmented task inference unaddressed.

Different from existing studies that optimize task processing and DT synchronization largely as separate operations, this work investigates their joint optimization in a task-driven CDT system.
Specifically, task-processing decisions affect the reliability of inferred instructions reused for DT updating, while the resulting PT--DT bias and synchronization decisions influence subsequent task-processing quality.
By explicitly modeling this bidirectional coupling, we jointly optimize semantic extraction, knowledge retrieval, candidate-set selection, and PT--DT synchronization under inference-quality, delay, and long-term energy constraints.

\section{System Architecture and Operation}

\subsection{End--Edge--Cloud CDT Architecture}
\begin{figure}[!t]
    \centering
    \includegraphics[width=\linewidth,
    trim=0 11cm 0 2.5cm,
    clip
    ]{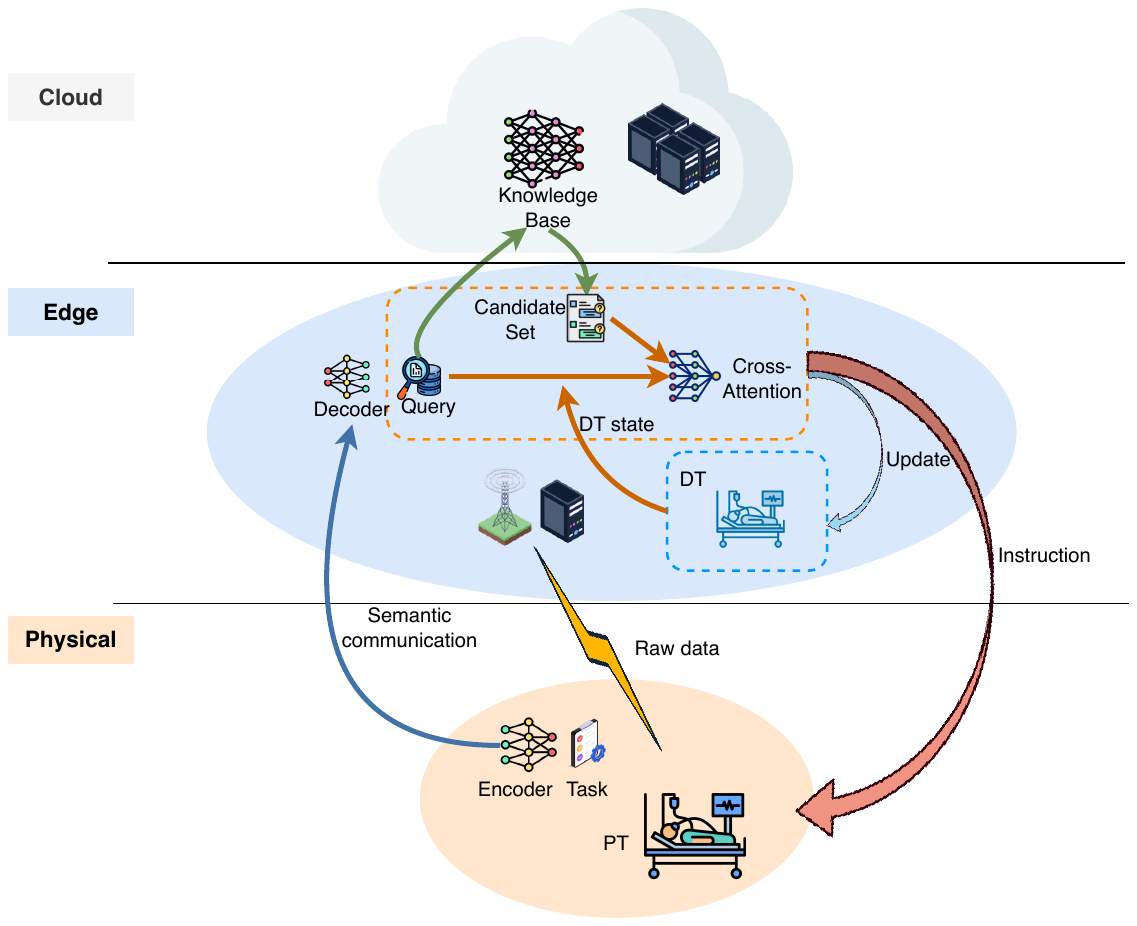}
    \caption{Architecture of the CDT system.}
    \label{fig:system_model}
\end{figure}
\begin{figure*}[!t]
    \centering
    \includegraphics[width=\textwidth,
    trim=1cm 10.9cm 1cm 6cm,
    clip
    ]{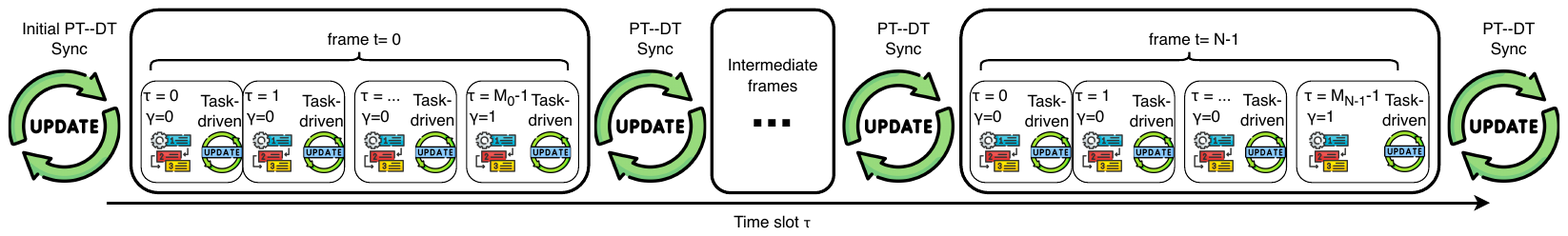}
    \caption{Hybrid DT update mechanism.}
    \label{fig:timeslot}
\end{figure*}

We consider a CDT system operating over the end--edge--cloud architecture as shown in Fig.~\ref{fig:system_model}. 
The system consists of four functional entities:
i) a PT, denoted by $\mathcal {I}$, which generates complex state-dependent tasks, extracts the task-relevant semantic information via a semantic encoder, and transmits the resulting payload to the edge;
ii) a DT, which maintains a virtual representation of the PT state at the network edge;
iii) an edge server (ES), denoted by $\mathcal {E}$, which hosts the DT, a semantic decoder for query reconstruction, and a re-ranking-based inference module; and
iv) a cloud center, denoted by $\mathcal {C}$, which hosts a large-scale knowledge base containing task-relevant knowledge items.
The edge-resident DT and inference module, together with the cloud knowledge base, constitute the CDT that assists the PT in complex task execution.

\subsection{Task Processing Workflow}
Each task follows a three-stage processing pipeline:
i) task semantic communication, which comprises semantic extraction at the PT, payload offloading to the ES, and semantic reconstruction at the ES;
ii) cloud knowledge retrieval, comprising ANN search and downloading of the retrieved knowledge items to the ES; and
iii) DT-aware candidate re-ranking at the ES.
The PT first extracts and transmits the task-relevant semantic information, which the ES reconstructs as a query.
The query is used to retrieve an initial candidate set from the cloud knowledge base according to semantic relevance.
Because this retrieval stage is based only on the reconstructed task query and does not explicitly incorporate the current DT state representation, the ES appends this representation to the reconstructed query and re-ranks the candidates accordingly.
Finally, the candidate knowledge item with the highest re-ranking score is selected to complete the task inference, and the resulting instruction is delivered to the PT.

\subsection{Hybrid Task-Driven Update and PT--DT Synchronization}
To maintain the DT state during continuous task processing, the system adopts the hybrid DT update mechanism illustrated in Fig.~\ref{fig:timeslot}, which combines task-driven DT updates with intermittent direct PT--DT synchronization. 
After each task inference, the resulting instructions are delivered to both the PT and the DT, and the DT then updates its state accordingly, which constitutes a task-driven DT update.
Direct synchronization is triggered intermittently to calibrate the DT state and control the PT--DT bias.

The task-processing timeline is organized into a sequence of time slots, each of fixed duration $T_{\mathrm{slot}}$, and one task is generated and processed in each slot.
An initial PT--DT synchronization is performed at system startup.
The timeline is further organized into frames, each comprising the task slots between two consecutive synchronization operations.
Within a frame, the DT evolves through task-driven updates; when synchronization is triggered after a slot, the next frame begins after the synchronization is completed.
Let $t\in\mathcal{T}=\{0,1,\dots,N-1\}$ denote the frame index, and let $\tau\in\mathcal{T}_t=\{0,1,\dots,M_t-1\}$ denote the slot index within frame $t$, where $M_t\in\mathbb{N}^{+}$ is the number of slots in frame $t$.
At the beginning of slot $\tau$ in frame $t$, the system selects a binary decision variable $\gamma_t(\tau)\in\{0,1\}$, which indicates whether PT--DT synchronization will be triggered.
Specifically, $\gamma_t(\tau)=1$ indicates that PT--DT synchronization is triggered immediately after the current slot, whereas $\gamma_t(\tau)=0$ indicates that the system proceeds to the next task slot without synchronization.
Accordingly, frame $t$ ends once synchronization is triggered, and its length $M_t$ is endogenously determined by the synchronization decisions.

\subsection{Delay and Energy Models} \label{sec:delay_energy}
In this subsection, we characterize the delay and energy consumption of each processing component along the end--edge--cloud pipeline, together with the PT--DT synchronization overhead.

At the beginning of slot $\tau$ in frame $t$, PT $\mathcal I$ generates a task of size $D_t(\tau)$ bits.
Since both task offloading and PT--DT synchronization involve data transmission from the PT to the ES, they share the same uplink communication model. Accordingly, the achievable uplink transmission rate is given by
$r_{\mathcal I,\mathcal E}=W_{\mathcal I,\mathcal E}\log\!\left(1+\frac{g_{\mathcal I,\mathcal E}p_{\mathcal I}}{\sigma_{\mathcal I,\mathcal E}^2}\right)$, where $W_{\mathcal I,\mathcal E}$ denotes the uplink bandwidth, $g_{\mathcal I,\mathcal E}$ denotes the channel gain between PT $\mathcal I$ and ES $\mathcal E$, $p_{\mathcal I}$ denotes the uplink transmission power of PT $\mathcal I$, and $\sigma_{\mathcal I,\mathcal E}^2$ denotes the receiver noise power under the AWGN assumption.

PT $\mathcal I$ first performs local semantic extraction on the generated task.
Following the semantic extraction coefficient abstraction adopted in semantic communication systems~\cite{11361155}, we introduce a controllable semantic extraction coefficient $\alpha_t(\tau)\in(0,1]$ to characterize the semantic retention level of the task.
Specifically, $\alpha_t(\tau)$ is defined as the ratio of the extracted semantic payload size to the raw task size.
Thus, a larger $\alpha_t(\tau)$ corresponds to retaining a richer semantic representation of the original task, whereas a smaller $\alpha_t(\tau)$ indicates a higher degree of semantic compression. 
Accordingly, the semantic payload generated from the task is $S_t(\tau)=D_t(\tau)\alpha_t(\tau)$. 
We assume that the PT performs semantic extraction at its maximum operating frequency $f_{\max}$.
Following the empirical semantic-extraction latency model in~\cite{11361155,10287133}, the corresponding extraction delay is modeled as
\begin{equation}
T_t^\mathrm{ext}(\tau)=\frac{C_1S_t(\tau)}{f_{\max}\alpha_t(\tau)^{C_2}},
\end{equation} 
where $C_1$ and $C_2$ are positive encoder-specific fitting parameters calibrated offline from empirical latency measurements of the adopted semantic encoder under different task sizes and semantic extraction coefficients.
Once calibrated, these parameters remain fixed during online optimization.

Following the widely used power dissipation model for CMOS circuits~\cite{10876797}, the energy consumption of semantic extraction is given by
\begin{equation}
    E_t^\mathrm{ext}(\tau)=\kappa_{\mathcal I}(f_{\max})^3T_t^\mathrm{ext}(\tau),
\end{equation}
where $\kappa_{\mathcal I}$ denotes the effective switched capacitance of PT $\mathcal I$.
The extracted semantic payload is then offloaded to ES $\mathcal E$, and the corresponding transmission delay and energy consumption are given by
\begin{equation}
    T_t^\mathrm{off}(\tau)=\frac{S_t(\tau)}{r_{\mathcal I,\mathcal E}},
\end{equation}
\begin{equation}
    E_t^\mathrm{off}(\tau)= p_{\mathcal I}T_t^\mathrm{off}(\tau).
\end{equation}

Upon receiving the uploaded semantic payload, ES $\mathcal E$ reconstructs it into two representations for subsequent processing:
i) a fixed-dimensional embedding for knowledge retrieval and
ii) a fixed-length sequence of semantic tokens for candidate re-ranking.
Similar to semantic extraction, the required semantic reconstruction delay and energy consumption are modeled as
\begin{equation}
    T_t^\mathrm{rec}(\tau)=\frac{C_3S_t(\tau)}{f_{\mathcal E}\alpha_t(\tau)^{C_4}},
\end{equation}
\begin{equation}
    E_t^\mathrm{rec}(\tau)=\kappa_{\mathcal E}(f_{\mathcal E})^3T_t^\mathrm{rec}(\tau),
\end{equation}
where $C_3$ and $C_4$ are positive decoder-specific fitting parameters obtained through offline latency profiling and fixed during online optimization, $f_{\mathcal E}$ denotes the operating frequency of ES $\mathcal E$, and $\kappa_{\mathcal E}$ denotes the effective switched capacitance of ES $\mathcal E$, which depends on its chip architecture.

The reconstructed query embedding is forwarded to the cloud center for knowledge retrieval. Since only a compact query embedding is transmitted, the corresponding edge-to-cloud transmission delay and energy consumption are negligible and therefore omitted. Consequently, only the cloud-side retrieval cost and the cloud-to-edge knowledge downloading cost are explicitly modeled in the following.

The knowledge base contains $B$ items, each represented by a dense semantic vector and indexed using a hierarchical graph-based ANN structure such as hierarchical navigable small world (HNSW).
HNSW avoids exhaustive comparison and exhibits approximately logarithmic complexity in $B$~\cite{HNSW_ref}.
To regulate the recall--latency tradeoff, we introduce a retrieval intensity variable $e_t(\tau)\in\mathbb{N}^{+}$, corresponding to the \textit{efSearch} parameter in HNSW.
A larger $e_t(\tau)$ explores more intermediate nodes and can improve retrieval recall at the expense of additional delay and energy.
This improvement, however, saturates once the search breadth is sufficiently large. 
We therefore denote by $e_{\max}$ the retrieval intensity beyond which the recall of the ANN search saturates.
Since the actual retrieval latency is affected by both the HNSW search workload and implementation-dependent factors, we adopt the following complexity-inspired latency surrogate:
\begin{equation}
    T_t^\mathrm{ret}(\tau) = C_5\,e_t(\tau)\log(B),
\end{equation}
where $C_5>0$ is an implementation-specific HNSW latency coefficient obtained through offline profiling and fixed during online optimization.

After cloud-side retrieval, the ES retains the $K_t(\tau)\in\mathbb N^{+}$ highest-scoring retrieved items for DT-aware re-ranking.
Approximating each knowledge item by an average payload size $\bar s$, the cloud-to-edge downloading delay is
\begin{equation}
    T_t^\mathrm{dow}(\tau) = \frac{K_t(\tau)\bar{s}}{r_{\mathcal{C},\mathcal{E}}},
\end{equation}
where $r_{\mathcal C,\mathcal E}$ represents the transmission rate of the cloud-to-edge fiber link and is assumed to be constant due to its abundant bandwidth and stable communication environment.

Although cloud resources are assumed to be sufficiently provisioned, cloud-side retrieval and cloud-to-edge knowledge downloading still incur non-negligible operational energy when continuously serving CDT tasks over a large-scale knowledge base. Therefore, both energy components are incorporated into the long-term average system energy constraint. The corresponding energy consumption components are given by
\begin{equation}
    E_t^\mathrm{ret}(\tau)=\kappa_{\mathcal C}(f_{\mathcal C})^3T_t^\mathrm{ret}(\tau),
\end{equation}
\begin{equation}
    E_t^\mathrm{dow}(\tau)=p_{\mathcal C}T_t^\mathrm{dow}(\tau),
\end{equation}
where $f_{\mathcal C}$ is the operating frequency of cloud $\mathcal C$, $\kappa_{\mathcal C}$ is the effective switched capacitance of cloud $\mathcal C$, and $p_{\mathcal C}$ is the constant transmission power of the cloud-to-edge fiber link.

After the retrieved top-$K_t(\tau)$ knowledge items are downloaded, ES $\mathcal E$ performs DT-aware re-ranking.
The re-ranking delay depends on both the candidate-set size $K_t(\tau)$ and the per-candidate scoring cost.
As detailed in Section~\ref{sec:Re-ranking}, each candidate knowledge item is represented by four semantic aspect embeddings corresponding to its entity, relation, task-type, and context aspects and is scored against the $n_q+1$ tokens of the DT-enhanced query.
With the attention parameters fixed, the knowledge-side projections are precomputed offline, while the query-side projections are reused across candidates within each slot.
Hence, the candidate-dependent online scoring workload scales as
$O\!\left(4(n_q+1)d\right)$ per candidate, where $d$ is the embedding dimension.
Accordingly, the corresponding re-ranking delay and energy consumption are approximated as
\begin{equation}
    T_{t}^\mathrm{rer}(\tau)=C_6K_t(\tau)(n_q+1)d,
\end{equation}
\begin{equation}
    E_{t}^\mathrm{rer}(\tau)= \kappa_{\mathcal E}\,(f_{\mathcal E})^3\,T_t^\mathrm{rer}(\tau),
\end{equation}
where $C_6>0$ is calibrated offline from the latency of the adopted cross-attention model on the target hardware and absorbs the fixed four-aspect factor.

The overall task inference delay is obtained by aggregating the delays incurred by semantic extraction, task offloading, semantic reconstruction, cloud retrieval, knowledge downloading, and DT-aware re-ranking, i.e.,
\begin{equation}
\begin{split}
    T^\mathrm{inf}_t(\tau) = &\,T_t^\mathrm{ext}(\tau)+T_t^\mathrm{off}(\tau)+T_t^\mathrm{rec}(\tau)\\ & +  T_t^\mathrm{ret}(\tau)+T_t^\mathrm{dow}(\tau)+T_t^\mathrm{rer}(\tau).
\end{split}
\end{equation}

If $\gamma_t(\tau)=1$, the PT synchronizes $D_{\mathcal I,\mathcal E}$ bits of state information with its DT  after slot $\tau$ of frame $t$.
The synchronization delay is therefore excluded from the current task's inference-deadline constraint but remains part of the long-term delay and energy accounting.
Under the tail-accounting mechanism, the synchronization delay and energy consumption are accounted for in the triggering slot:
\begin{equation}
    T_t^\mathrm{syn}(\tau)=\gamma_t(\tau)\frac{D_{\mathcal I,\mathcal E}}{r_{\mathcal I,\mathcal E}},
\end{equation}
\begin{equation}
    E_t^\mathrm{syn}(\tau)= \gamma_t(\tau)p_{\mathcal I}\frac{D_{\mathcal I,\mathcal E}}{r_{\mathcal I,\mathcal E}}.
\end{equation}

By aggregating all processing components and the tail-accounted synchronization overhead, the total system delay and energy consumption associated with slot $\tau$ of frame $t$ are respectively given by
\begin{equation}
    T^\mathrm{sys}_t(\tau) = T^\mathrm{inf}_t(\tau)+T_t^\mathrm{syn}(\tau),
    \label{total system delay}
\end{equation}
\begin{equation}
\begin{split}
    E_t^\mathrm{sys}(\tau)=&\,
    E_t^\mathrm{ext}(\tau)+E_t^\mathrm{off}(\tau)+E_t^\mathrm{rec}(\tau)+E_t^\mathrm{ret}(\tau)\\
    &+E_t^\mathrm{dow}(\tau)+E_t^\mathrm{rer}(\tau)
    +E_t^\mathrm{syn}(\tau).
\end{split}
\end{equation}

\section{Bias-Aware CDT Performance Modeling}
\label{sec:performance_model}

In this section, we develop performance models that characterize how the control variables affect task-level inference quality in the considered CDT system.
We first model the semantic reconstruction accuracy at the ES, and then present the DT-aware candidate re-ranking mechanism that evaluates the retrieved knowledge items under the DT-estimated PT state.
On this basis, we propose a reliability-driven PT--DT bias evolution model to characterize the impact of task-driven DT updates, and finally derive a tractable lower bound on the conditional expected inference-quality surrogate, which serves as the quality metric in the subsequent long-term optimization.

\subsection{Semantic Reconstruction Quality}

To characterize the quality of semantic reconstruction at the ES, let $X_t(\tau)$ denote the ground-truth task-relevant semantic information of the task in slot $\tau$ of frame $t$, and let $\hat X_t(\tau)$ denote its reconstructed counterpart at the ES.
Following~\cite{11361155}, the query semantic reconstruction accuracy
$\phi_t(\tau)\in[0,1]$ is defined as the probability that the reconstructed semantics correctly match the ground truth, i.e., $\mathbb P\big(\hat X_t(\tau)=X_t(\tau)\big)=\phi_t(\tau)$.
A larger $\phi_t(\tau)$ indicates that more task-relevant semantic information is preserved for subsequent knowledge retrieval and candidate re-ranking.
Following the capped Cobb--Douglas reconstruction-accuracy model in~\cite{11361155}, in which the reconstruction accuracy increases with both the semantic extraction coefficient and the reconstruction-resource level, we characterize $\phi_t(\tau)$ as an increasing function of $\alpha_t(\tau)$.
We assume that the reconstruction resources at ES $\mathcal E$ are fixed and their effect is absorbed into the fitting coefficient $C_7$, which produces the simplified reconstruction-accuracy model
\begin{equation}
\phi_t(\tau)
=\min\left\{
C_7\big(\alpha_t(\tau)\big)^{C_8},\,1 \right\},
\end{equation}
where $C_7>0$ and $C_8>0$ are reconstruction-quality mapping parameters calibrated offline from the measured reconstruction accuracy of the adopted semantic encoder--decoder model under different semantic extraction coefficients and fixed during online optimization.
The minimization enforces $\phi_t(\tau)\le 1$ and models the saturation of reconstruction accuracy when the retained semantic information is sufficiently rich.

\subsection{DT-Aware Candidate Re-ranking}
\label{sec:Re-ranking}
Based on the reconstructed query embedding, the cloud center performs ANN retrieval over the knowledge base to generate an initial candidate set.
Let $\mathcal B=\{G_1,G_2,\dots,G_B\}$ denote the cloud knowledge base, where each knowledge item $G_b$ is associated with a dense semantic embedding $v_b\in\mathbb R^d$.
Let $z_t(\tau)\in\mathbb R^d$ denote the reconstructed query embedding in slot $\tau$ of frame $t$.
The semantic relevance between the query and the knowledge item $G_b$ is measured by the cosine similarity, i.e.,
\begin{equation}
    R_{t,b}(\tau)=\frac{z_t(\tau)^\top v_b}{\|z_t(\tau)\|\|v_b\|}.
\end{equation}
Due to the large scale of the knowledge base, only a subset of knowledge items is explored during ANN search.
Let $\Omega_t(e_t(\tau))\subseteq\mathcal B$ denote the explored subset, where the retrieval intensity $e_t(\tau)$ controls the search breadth.
A larger $e_t(\tau)$ enables broader exploration and may improve retrieval recall, but it also incurs a longer retrieval delay and higher cloud-side retrieval energy consumption. 
The initial candidate set is then obtained by selecting the top-$K_t(\tau)$ knowledge items with the highest retrieval scores from the explored subset, i.e.,
\begin{equation}
    \mathcal G_t(\tau)=
    \operatorname{Top}_{K_t(\tau)}
    \left(
    \Omega_t(e_t(\tau));\,R_{t,b}(\tau)
    \right),
\end{equation}
where $\operatorname{Top}_{K_t(\tau)}(\cdot)$ returns the $K_t(\tau)$ knowledge items associated with the largest retrieval scores in its input set.
The requirement $K_t(\tau)\leq e_t(\tau)$ is consistent with the
condition $\textit{efSearch}\geq K$ in HNSW implementations.

To evaluate the retrieved candidates under the DT-estimated PT state, we employ a DT-aware re-ranking mechanism that extends the cross-attention knowledge evaluation framework in~\cite{Hao2017CrossAttention} by incorporating the DT state into the query representation.
We index the retained candidate set as $\mathcal G_t(\tau)=\{G_{t,l}(\tau)\}_{l=1}^{K_t(\tau)}$.
Let $\hat Q_t(\tau)=(\hat x_{t,1}(\tau),\hat x_{t,2}(\tau),\dots,\hat x_{t,n_q}(\tau))$ denote the reconstructed query token sequence, where $n_q$ is fixed. 
Each query token is embedded as $\tilde h_{t,j}(\tau)\in\mathbb R^d$, $j=1,\dots,n_q$. 
To incorporate the current DT state into re-ranking, the DT state representation $\hat y_t(\tau)\in\mathbb R^d$ is appended to the query sequence as an additional state token, and the resulting $(n_q+1)$-token sequence is referred to as the DT-enhanced query:
\begin{equation}
    h_{t,j}(\tau)=\begin{cases}\tilde{h}_{t,j}(\tau), &j=1,\dots,n_q,\\\hat y_t(\tau), &j=n_q+1.\end{cases}
\end{equation}

Inspired by cross-attention-based knowledge-base question-answering models that represent candidates using entity, relation, type, and contextual information~\cite{Hao2017CrossAttention}, we represent each candidate knowledge item $G_{t,l}(\tau)\in\mathcal G_t(\tau)$ using four semantic aspect embeddings, denoted by $\{m_{t,l,i}(\tau)\}_{i=1}^{4}$, where $m_{t,l,i}(\tau)\in\mathbb R^d$.
These aspect embeddings are precomputed and stored with each knowledge item; the indices $t$, $\tau$, and $l$ only reflect the slot-dependent candidate selection.
These embeddings correspond to the entity, relation, task-type, and context aspects of the candidate knowledge item, respectively, where the task-type aspect characterizes its functional category or service type in the CDT setting.
Adapting the aspect-to-query attention mechanism in~\cite{Hao2017CrossAttention}, we allow each candidate aspect to selectively focus on the most relevant tokens in the DT-enhanced query.
In contrast to the original formulation, the current DT state representation is appended as an additional query token, allowing the relevance evaluation to jointly account for the reconstructed task semantics and the DT-estimated PT state.
Specifically, the attention weight from the $i$-th aspect of candidate $G_{t,l}(\tau)$ to the $j$-th token of the DT-enhanced query is given by
\begin{subequations}
\label{eq:aspect-to-query-attention}
\begin{equation}
\label{eq:aspect-to-query-logit}
\begin{aligned}
\omega_{t,l,i,j}(\tau)=\mathbf u_{\rho}^{\top}\tanh\!\left(
\mathbf W_{\rho}\left[h_{t,j}(\tau);m_{t,l,i}(\tau)\right] +\mathbf b_{\rho}\right),
\end{aligned}
\end{equation}
\begin{equation}
\label{eq:aspect-to-query-weight}
\rho_{t,l,i,j}(\tau)=\frac{\exp\!\left(\omega_{t,l,i,j}(\tau)\right)}{\sum_{k=1}^{n_q+1}\exp\!\left(\omega_{t,l,i,k}(\tau)\right)
},
\end{equation}
\end{subequations}
where $\mathbf W_{\rho}\in\mathbb R^{d\times 2d}$ is an intermediate matrix, $\mathbf b_{\rho} \in\mathbb R^d$ is the offset, and $\mathbf u_{\rho}\in\mathbb R^d$ maps the resulting nonlinear representation to a scalar compatibility score.

The aspect-conditioned query representation is then obtained by aggregating the DT-enhanced query tokens as
\begin{equation}
    \tilde{q}_{t,l,i}(\tau)= \sum_{j=1}^{n_q+1}{\rho_{t,l,i,j}(\tau)h_{t,j}(\tau)}.
\end{equation}
The semantic matching score between the aspect-conditioned query representation and the corresponding candidate aspect is then defined as
\begin{equation}
\psi_{t,l,i}(\tau)
=
\operatorname{sigmoid}\!\left(\frac{\tilde q_{t,l,i}^{\top}(\tau)m_{t,l,i}(\tau)}{\sqrt d}
\right),
\end{equation}
where the scaling factor $\sqrt d$ controls the magnitude of the inner product as the embedding dimension increases.
The sigmoid function maps the scaled inner-product similarity to $(0,1)$, yielding a bounded compatibility score that can be consistently aggregated across different semantic aspects.
Hence, $\psi_{t,l,i}(\tau)\in(0,1)$ measures the semantic compatibility between the $i$-th candidate aspect and the DT-enhanced query.

Adapting the query-to-aspect attention mechanism in~\cite{Hao2017CrossAttention}, we allow the DT-enhanced query to assign different importance weights to the four candidate aspects.
This is motivated by the fact that different tasks may rely primarily on different types of knowledge information, such as the candidate relation, task type, or contextual constraints.
Specifically, the global query representation is obtained by average pooling over the $n_q+1$ DT-enhanced query tokens as
\begin{equation}
    \bar q_t(\tau)= \frac{1}{n_q+1}\sum_{j=1}^{n_q+1}h_{t,j}(\tau).
\end{equation}
The corresponding normalized aspect importance is computed by applying a softmax operation over the four semantic aspects, i.e.,
\begin{subequations}
\label{eq:query-to-aspect-attention}
\begin{equation}
\label{eq:query-to-aspect-logit}
\begin{aligned}
w_{t,l,i}(\tau)=\mathbf u_{\theta}^{\top}\tanh\!\left(\mathbf W_{\theta}\left[\bar q_t(\tau);m_{t,l,i}(\tau)\right]+\mathbf b_{\theta}\right),
\end{aligned}
\end{equation}
\begin{equation}
\label{eq:query-to-aspect-weight}
\theta_{t,l,i}(\tau)=\frac{\exp\!\left(w_{t,l,i}(\tau)\right)
}{\sum_{k=1}^{4}\exp\!\left(w_{t,l,k}(\tau)\right)},
\end{equation}
\end{subequations}
where $\mathbf W_{\theta}\in\mathbb R^{d\times 2d}$ is another intermediate matrix, $\mathbf b_{\theta}\in\mathbb R^d$ is the corresponding offset, and $\mathbf u_{\theta}\in\mathbb R^d$ transforms the resulting nonlinear representation into a scalar aspect-importance score.
Following the offline training strategy in~\cite{Hao2017CrossAttention}, the attention parameters $\mathbf W_\rho, \mathbf W_\theta, \mathbf u_\rho, \mathbf u_\theta, \mathbf b_\rho$, and $\mathbf b_\theta$ can be trained offline using labeled task--knowledge relevance pairs and remain fixed during the subsequent online control process.
The score $w_{t,l,i}(\tau)$ quantifies the relevance of the $i$-th candidate aspect to the global DT-enhanced query representation.
After softmax normalization, $\theta_{t,l,i}(\tau)$ represents the relative importance of this aspect among the four aspects of candidate $G_{t,l}(\tau)$.

The re-ranking score of candidate knowledge item $G_{t,l}(\tau)$ is obtained by aggregating the aspect-level semantic matching scores according to their corresponding attention weights, i.e.,
\begin{equation}
    \Psi_{t,l}(\tau)=\sum_{i=1}^4{\theta_{t,l,i}(\tau)\psi_{t,l,i}(\tau)}.
\end{equation}
Since $\sum_{i=1}^{4}\theta_{t,l,i}(\tau)=1$ and $\psi_{t,l,i}(\tau)\in(0,1)$, the resulting score satisfies $\Psi_{t,l}(\tau)\in(0,1)$.
It represents a bounded candidate-level relevance score conditioned on the reconstructed task semantics and the current DT-estimated PT state.
The ES then selects the candidate knowledge item with the highest re-ranking score, given by
\begin{equation}
l_t^{\star}(\tau)
=
\arg\max_{l\in\{1,\dots,K_t(\tau)\}}
\Psi_{t,l}(\tau),
\end{equation}
and the corresponding best re-ranking score is denoted by
\begin{equation}
\Psi_t^{\star}(\tau)
=
\max_{l\in\{1,\dots,K_t(\tau)\}}
\Psi_{t,l}(\tau).
\end{equation}
Thus, $\Psi_t^\star(\tau)$ quantifies the semantic compatibility of the selected candidate under the reconstructed query and the current DT-estimated state.
The selected knowledge item is subsequently used to produce the task instruction delivered to both the PT and the DT, while the corresponding generation mapping is abstracted in the subsequent optimization.

\subsection{Reliability-Driven PT--DT Bias Evolution}
\label{sec:Bias Evolution}
It should be noted that the DT-aware re-ranking process is performed using the estimated DT state rather than the actual PT state.
To characterize the deviation between the physical twin and its digital counterpart, we define the PT--DT bias magnitude in slot $\tau$ of frame $t$ as $\Delta_t(\tau)=\|y_t(\tau)-\hat y_t(\tau)\|$, where $y_t(\tau)\in\mathbb R^d$ and $\hat y_t(\tau)\in\mathbb R^d$ denote the vector representations of the actual PT state and its DT-estimated counterpart, respectively.
At the beginning of each frame, a completed PT--DT synchronization is assumed to overwrite the DT-estimated state with the latest synchronized PT state representation.
For analytical tractability, the residual synchronization error after this refresh is neglected, so that $\hat y_t(0)=y_t(0)$ and the initial PT--DT bias in frame $t$ satisfies $\Delta_t(0)=0$.

After synchronization, the ES updates the DT state in a task-driven manner without continuously observing the actual PT state.
Hence, the instantaneous bias magnitude $\Delta_t(\tau)$ and its exact impact on the re-ranking outcome under the actual PT state cannot be directly evaluated.
A similar difficulty arises in the perturbation analysis of uncertain dynamical systems, where the exact error dynamics are unavailable and the error propagation is instead characterized by a norm envelope consisting of an induced-gain (Lipschitz) term and an additive disturbance term~\cite{khalil2002nonlinear, zhou1996robust}.
An analogous accumulate-and-reset structure also appears in remote state estimation with intermittent observations, where the estimation error grows recursively between successful observations and is corrected upon each arrival~\cite{1333199}.
Motivated by these established characterizations, we develop a reliability-driven recursive model to characterize how task-driven DT updates propagate the existing PT--DT bias and introduce new state mismatch.
Specifically, the bias evolution is modeled via the following affine recursive upper bound:
\begin{equation}
  \Delta_t(\tau) \le \beta_t(\tau-1) \Delta_t(\tau-1) + \delta_t(\tau-1), \quad \tau \ge 1 ,   
\end{equation}
where $\beta_t(\tau-1)\geq0$ characterizes the propagation of the existing bias after the task-driven DT update, whereas $\delta_t(\tau-1)\geq0$ captures the newly introduced mismatch during that update.
This recursive form separates the propagation of historical bias
from the mismatch introduced during the current update and provides
a tractable upper bound on the PT--DT bias evolution without requiring
the exact PT and DT state-transition dynamics.

The two coefficients are modeled as reliability-dependent quantities:
\begin{equation}
    \beta_t(\tau-1)=F_a(\eta_t(\tau-1))\xi_t(\tau-1),
\end{equation}
\begin{equation}
    \delta_t(\tau-1)=F_m(\eta_t(\tau-1))\zeta_t(\tau-1),
\end{equation}
where $\eta_t(\tau-1) = \phi_t(\tau-1)\Psi_t^\star(\tau-1)$ denotes the task-level inference reliability and serves as an observable proxy for the reliability of the subsequent task-driven DT update. 
The nonnegative random perturbations $\xi_t(\tau-1)$ and $\zeta_t(\tau-1)$ capture stochastic variations in the update process and satisfy $\mathbb E\left[\xi_t(\tau-1)\right]=\mathbb E\left[\zeta_t(\tau-1)\right]=1$.
Motivated by prior work modeling the effect of data distortion on DT update accuracy~\cite{11429083}, we adopt a confidence-aware update assumption that more reliable task inference provides more trustworthy information for DT state updating.
Accordingly, $F_a(\cdot)$ and $F_m(\cdot)$ are assumed to be non-increasing functions of $\eta_t(\tau-1)$.
Here, $F_a(\cdot)$ specifies the nominal propagation factor of the historical PT--DT bias, while $F_m(\cdot)$ specifies the nominal mismatch-injection level of the current update.
Intuitively, when the reconstructed query and the selected candidate knowledge item are more reliable, the task-driven update is less likely to retain the previous state discrepancy or introduce an erroneous state adjustment.
Consistent with this interpretation, $F_m(\eta)$ is assumed to approach zero as $\eta$ approaches one, whereas a low reliability may yield $F_a(\eta)>1$, in which case the historical bias is amplified across task-driven updates.

Conditioned on the current observed DT state, reconstructed query, and control decisions, the inference reliability $\eta_t(\tau-1)$ is treated as an observed deterministic quantity.
In the following, the expectation is taken with respect to the random perturbations $\xi_t(\tau-1)$ and $\zeta_t(\tau-1)$, conditioned on the observed reliability trajectory.
For notational simplicity, the conditioning is omitted.
We assume that $\xi_t(\tau-1)$ is independent of $\Delta_t(\tau-1)$ under this conditioning, and that both perturbations have unit conditional mean. 

\begin{proposition}
\label{prop:bias_bound}
Under the above conditioning, the expected PT--DT bias in slot $\tau\ge1$ of frame $t$ is upper-bounded by
\begin{equation}
\mathbb E\!\left[\Delta_t(\tau)\right]\leq\overline{\Delta}_t(\tau)
=\sum_{j=0}^{\tau-1}F_m\!\left(\eta_t(j)\right)
\prod_{i=j+1}^{\tau-1}F_a\!\left(\eta_t(i)\right),
\end{equation}
where an empty product is defined as one.
We additionally define $\overline{\Delta}_t(0)=0$, consistent with $\Delta_t(0)=0$.
\end{proposition}
\begin{IEEEproof}
Taking the conditional expectation of the bias recursion and using the independence of $\xi_t(\tau-1)$ from $\Delta_t(\tau-1)$ together with $\mathbb E[\xi_t(\tau-1)]=\mathbb E[\zeta_t(\tau-1)]=1$ yields $\mathbb E[\Delta_t(\tau)]\le F_a(\eta_t(\tau-1))\,\mathbb E[\Delta_t(\tau-1)] +F_m(\eta_t(\tau-1))$.
Unrolling this scalar recursion with the initial condition $\Delta_t(0)=0$ gives the claimed bound.
\end{IEEEproof}
Therefore, $\overline{\Delta}_t(\tau)$ serves as a reliability-driven upper bound on the expected PT--DT bias and is used to quantify the impact of DT state mismatch on inference quality.

\subsection{Bias-Aware Inference Quality Bound}
Building on the reconstruction, re-ranking, and bias models established above, we now derive a tractable quality metric that couples semantic information preservation, knowledge matching, and PT--DT state bias.
Deriving an exact task-success model is challenging since i) the actual PT state is unavailable to ES $\mathcal E$ at the decision time, and ii) the mapping from the selected knowledge item to the resulting task-execution quality is neither directly observable nor explicitly modeled.
Accordingly, we define the following bias-aware task quality surrogate
\begin{equation}
A_t(\tau)
=\phi_t(\tau)\Psi_t^{\star}(\tau)
-
\lambda\Delta_t(\tau).
\label{inference quality}
\end{equation}
Here, $\phi_t(\tau)\Psi_t^{\star}(\tau)$ is a DT-based inference
reliability term: $\phi_t(\tau)$ quantifies the probability of correct query semantic reconstruction, while $\Psi_t^{\star}(\tau)$ measures the compatibility of the selected candidate under the reconstructed query and the DT-estimated state.
The term $\lambda\Delta_t(\tau)$ penalizes the quality degradation associated with the PT--DT bias, where $\lambda>0$ is a design parameter controlling the sensitivity of the inference-quality surrogate to such bias. 
It is selected offline using a validation set and remains fixed during online optimization.
Although $A_t(\tau)$ characterizes the instantaneous task-level quality surrogate, the PT--DT bias magnitude $\Delta_t(\tau)$ is not directly observable during online inference.
Under the conditioning adopted in the PT--DT bias evolution model, in which $\phi_t(\tau)$ and $\Psi_t^{\star}(\tau)$ are treated as observed deterministic quantities, the conditional expectation of the bias-aware task quality surrogate is given by
\begin{equation}
\mathbb{E}\!\left[A_t(\tau)\right]=\phi_t(\tau)\Psi_t^{\star}(\tau)-\lambda\mathbb{E}\!\left[\Delta_t(\tau)\right].
\label{expected-inference-quality}
\end{equation}

\begin{corollary}
\label{cor:quality_bound}
Under the above conditioning, the conditional expected inference-quality surrogate is lower-bounded by
\begin{equation}
\mathbb E\!\left[A_t(\tau)\right]\ge
\widetilde{A}_t(\tau)
=\phi_t(\tau)\Psi_t^{\star}(\tau)-\lambda\overline{\Delta}_t(\tau).
\label{lower bound inference quality}
\end{equation}
\end{corollary}
\begin{IEEEproof}
Substituting the upper bound $\mathbb E[\Delta_t(\tau)]\le\overline\Delta_t(\tau)$
from Proposition~\ref{prop:bias_bound} into \eqref{expected-inference-quality}
yields \eqref{lower bound inference quality}.
\end{IEEEproof}
The bound $\widetilde{A}_t(\tau)$ is conservative by construction and is adopted as the quality metric in the subsequent long-term optimization.

\section{Long-Term Task Performance Optimization}

\subsection{Problem Formulation}
We quantify task performance using a utility function that captures the trade-off between inference quality and system delay.
Based on the conservative quality bound in Corollary~\ref{cor:quality_bound}, the tractable system utility in slot $\tau$ of frame $t$ is defined as
\begin{equation}
\widetilde{U}_t(\tau)=\widetilde{A}_t(\tau)
-\mu T_t^\mathrm{sys}(\tau),
\label{system utility}
\end{equation}
where $\mu>0$ is a weighting factor that converts the system delay into the utility scale and controls the quality--delay tradeoff.
Since $\widetilde{A}_t(\tau)$ lower-bounds the expected inference-quality surrogate, $\widetilde{U}_t(\tau)$ provides a conservative lower bound on the corresponding expected surrogate utility, i.e.,
$\widetilde{U}_t(\tau)\le\mathbb E[A_t(\tau)]-\mu T_t^\mathrm{sys}(\tau)$.

The objective is to jointly optimize the semantic extraction coefficient $\alpha_t(\tau)$, retrieval intensity $e_t(\tau)$, candidate-set size $K_t(\tau)$, and PT--DT synchronization decision $\gamma_t(\tau)$, so as to maximize the long-term average system utility subject to task-processing, inference-quality, and average-energy constraints. 
The average system utility over the $N$ frames is defined as
\begin{equation}
    U(N)=\frac{1}{\sum_{t=0}^{N-1} M_t}\sum_{t=0}^{N-1} \sum_{\tau=0}^{M_t-1} \widetilde{U}_t(\tau).
\end{equation}
Accordingly, the corresponding long-term system optimization problem can be formulated as
\begin{subequations}
\label{P1}
\begin{alignat}{2}
    \mathcal{P}_1:\quad&\max_{\{\alpha_t(\tau),e_t(\tau),K_t(\tau),\gamma_t(\tau)\}}\lim_{N \to \infty}U(N) \label{P1-objective} \\
    \text{s.t. }\quad & \alpha_t(\tau) \in (0,1] , \hspace{1em} \forall t \in \mathcal{T}, \forall \tau \in \mathcal{T}_t, \label{st-alpha}\\
    & \gamma_t(\tau) \in \{0,1\}, \hspace{1em} \forall t \in \mathcal{T}, \forall \tau \in \mathcal{T}_t, \label{st-gamma} \\
    & \begin{aligned}
    K_t(\tau) \le e_t(\tau) \le e_{\max}, & \hspace{1em} K_t(\tau), e_t(\tau) \in \mathbb{N}^+, \\ & \hspace{1em} \forall t \in \mathcal{T}, \forall \tau \in \mathcal{T}_t, 
    \end{aligned} \label{st-K-e}\\
    & T^\mathrm{inf}_t(\tau) \le T_{\mathrm{slot}}, \hspace{1em} \forall t \in \mathcal{T}, \forall \tau \in \mathcal{T}_t, \label{st-delay}\\
    & \widetilde{A}_t(\tau) \geq A_{\min} , \hspace{1em} \forall t \in \mathcal{T}, \forall \tau \in \mathcal{T}_t, \label{st-accuracy}\\
    & \lim_{N\to\infty}\frac{1}{\sum_{t=0}^{N-1}M_t}\sum_{t=0}^{N-1}\sum_{\tau=0}^{M_t-1}E_t^\mathrm{sys}(\tau)\le E_{\mathrm{avg}}. \label{st-energy}
\end{alignat}
\end{subequations}
Here, constraint \eqref{st-alpha} specifies the feasible range of the semantic extraction coefficient, while \eqref{st-gamma} restricts the synchronization decision to a binary variable.
Constraints \eqref{st-K-e} ensure that the candidate-set size does not exceed the explored search breadth, the retrieval intensity does not exceed the recall-saturation level $e_{\max}$, and both variables take positive integer values. 
Constraint \eqref{st-delay} guarantees that the inference-processing delay satisfies the slot-level deadline. 
Constraint \eqref{st-accuracy} ensures that the conservative lower bound on the expected inference quality surrogate remains above the prescribed service-quality threshold $A_{\min}\in(0,1)$, which is a sufficient condition for the expected quality surrogate to meet the threshold. 
Finally, constraint \eqref{st-energy} imposes a long-term average energy-consumption budget $E_{\mathrm{avg}}$ on the overall system.

\label{sec:problem_analysis}
Solving problem $\mathcal{P}_1$ is challenging due to its mixed-integer and non-convex structure and the tight coupling among its control variables across heterogeneous system resources.
Within each slot, $\alpha_t(\tau)$, $e_t(\tau)$, and $K_t(\tau)$ compete for the same delay budget in \eqref{st-delay} while jointly determining the inference reliability $\eta_t(\tau)=\phi_t(\tau)\Psi_t^{\star}(\tau)$, so that
saving resources at one stage of the pipeline degrades the resulting inference reliability.
The synchronization decision $\gamma_t(\tau)$ is coupled with these variables through the same reliability, since a lower reliability accelerates the accumulation of the PT--DT bias, as characterized in Section~\ref{sec:Bias Evolution}, and thus increases the need for synchronization.

Beyond this intra-slot coupling, $\mathcal{P}_1$ involves two distinct types of temporal coupling. 
The long-term average energy constraint \eqref{st-energy} couples energy consumption across the control horizon, whereas the PT--DT bias dynamics couple current decisions with the inference quality of future tasks.
Accordingly, $\mathcal{P}_1$ cannot be solved by independently maximizing the instantaneous utility in each slot, because synchronization incurs an immediate cost while reducing the PT--DT bias only for subsequent tasks.

\subsection{Lyapunov-Based Problem Transformation}
\label{sec:lyapunov}
In $\mathcal{P}_1$, the frame lengths $M_t$ are endogenously determined by the synchronization decisions and are therefore random, so that the long-term averages are taken over a doubly-indexed summation with a random inner range $M_t$.
We unfold the frame--slot timeline into a single global sequence of task slots indexed by $n$.
Specifically, let $N_g=\sum_{t=0}^{N-1}M_t$ denote the total number of task slots over the first $N$ frames, and define the corresponding global slot-index set as $\mathcal{T}_g=\{0,1,\ldots,N_g-1\}$.
The global slot index associated with slot $\tau$ in frame $t$ is $n=n(t,\tau)=\sum_{j=0}^{t-1}M_j+\tau,\quad \tau=0,1,\ldots,M_t-1.$
Accordingly, any slot-level quantity indexed by $(t,\tau)$ can be equivalently represented using the global slot index $n=n(t,\tau)$.
This re-indexing is introduced only for algorithmic presentation and does not alter the frame-based PT--DT synchronization mechanism.
In particular, the PT--DT bias is still recursively updated within each frame and reset to zero after a synchronization operation is completed.
Under the global slot index, problem $\mathcal{P}_1$ can be equivalently reformulated as
\begin{subequations}
\label{P2}
\begin{alignat}{2}
    \mathcal{P}_2:\quad&\max_{\{\alpha(n),e(n),K(n),\gamma(n)\}}\lim_{N_g \to \infty}\frac{1}{N_g}\sum_{n=0}^{N_g-1}\widetilde{U}(n) \label{P2-objective} \\
    \text{s.t. }\quad & \alpha(n) \in (0,1] , \hspace{1em} \forall n \in \mathcal{T}_g, \label{P2-alpha}\\ 
    & \gamma(n) \in \{0,1\}, \hspace{1em} \forall n \in \mathcal{T}_g, \label{P2-gamma}\\
    & \begin{aligned}
        K(n) \le e(n) \le e_{\max}, & \hspace{1em} K(n), e(n) \in \mathbb{N}^+, \\ & \hspace{1em} \forall n \in \mathcal{T}_g,
    \end{aligned} \label{P2-K-e}\\
    & \begin{aligned} 
        T^\mathrm{inf}(n) \le T_{\mathrm{slot}},
        & \hspace{1em} \forall n \in \mathcal{T}_g, \label{P2-delay} 
      \end{aligned} \\
    & \widetilde{A}(n) \geq A_{\min} , \hspace{1em} \forall n \in \mathcal{T}_g, \label{P2-quality}\\
    & \lim_{N_g\to\infty}\frac{1}{N_g}\sum_{n=0}^{N_g-1}E^\mathrm{sys}(n)\leq E_{\mathrm{avg}}.\label{P2-energy}
\end{alignat}
\end{subequations}
Here, $\widetilde{U}(n)$, $\widetilde{A}(n)$, $T^\mathrm{inf}(n)$, and $E^\mathrm{sys}(n)$ are the global-slot counterparts of $\widetilde{U}_t(\tau)$, $\widetilde{A}_t(\tau)$, $T_t^\mathrm{inf}(\tau)$, and $E_t^\mathrm{sys}(\tau)$, respectively.
Since $N_g=\sum_{t=0}^{N-1}M_t$, the objective and energy constraint in $\mathcal{P}_2$ are equivalent to their frame-indexed counterparts in $\mathcal{P}_1$, while the remaining constraints are per-slot conditions that carry over directly under the re-indexing.

As discussed in Section~\ref{sec:problem_analysis}, the long-term average energy constraint in \eqref{P2-energy} couples the decisions across different task slots.
With the aid of the Lyapunov optimization framework, we define a virtual deficit queue to track the cumulative deviation of the system energy consumption $E^\mathrm{sys}(n)$ from the long-term budget $E_{\mathrm{avg}}$, which evolves as
\begin{equation}
    H(n+1)= \max\{H(n)+ E^\mathrm{sys}(n)-E_{\mathrm{avg}},0\},
    \label{energy-deficit-queue}
\end{equation}
where $H(0)=0$.
To characterize the evolution of the virtual energy-deficit queue, we define the quadratic Lyapunov function as
\begin{equation}
    L(H(n))=\frac{1}{2}H^2(n).
    \label{lyapunov-function}
\end{equation}
The corresponding conditional Lyapunov drift is expressed as
\begin{equation}
    \mathcal{D}(H(n))= \mathbb{E}[L(H(n+1))-L(H(n))\mid H(n)].
    \label{lyapunov-drift}
\end{equation}

To maximize the long-term system utility while stabilizing the virtual energy-deficit queue, we define the Lyapunov drift-plus-penalty function as
\begin{equation}
    \mathcal{D}(H(n))-V\,\mathbb{E}[\widetilde{U}(n)\mid H(n)],
    \label{drift-plus-penalty}
\end{equation}
where $V>0$ is the Lyapunov control parameter that balances long-term inference quality and delay performance against energy-budget compliance. The following theorem establishes an upper bound on the drift-plus-penalty function.

\begin{theorem}
\label{thm:dpp_bound}
The drift-plus-penalty is bounded as
\begin{equation}
\begin{split}
    \mathcal{D}(H(n))&-V\,\mathbb{E}[\widetilde{U}(n)\mid H(n)] \\ &\leq  \Xi + \mathbb{E}[H(n)(E^\mathrm{sys}(n)-E_{\mathrm{avg}}) \mid H(n)] \\ &\hspace{1em} -V\,\mathbb{E}[\widetilde{U}(n)\mid H(n)],
    \label{drift-plus-penalty-bound}
\end{split}
\end{equation}
where $\Xi=\frac{1}{2}[(E^\mathrm{sys}_{\max})^2+(E_{\mathrm{avg}})^2]$ is a finite positive constant, and $E^\mathrm{sys}_{\max}$ represents the maximum feasible system energy consumption in a single task slot over all admissible decisions.
\end{theorem}

\begin{IEEEproof}
According to \eqref{energy-deficit-queue}, we have
\begin{equation}
    \begin{split}
        \frac{1}{2}&[(H(n+1))^2-(H(n))^2] \\ &\leq \Xi+H(n)(E^\mathrm{sys}(n)-E_{\mathrm{avg}}).
        \label{proof}
    \end{split}
\end{equation}
Taking the conditional expectation of both sides of \eqref{proof} given $H(n)$ yields
\begin{equation}
    \begin{split}
        \mathcal{D}(H(n))&= \mathbb{E}[L(H(n+1))-L(H(n)) \mid H(n)] \\& \leq \Xi + \mathbb{E}[H(n)(E^\mathrm{sys}(n)-E_{\mathrm{avg}}) \mid H(n)].
    \end{split}
    \label{conditional expectation}
\end{equation}
Adding $-V\,\mathbb{E}[\widetilde{U}(n)\mid H(n)]$ to both sides of \eqref{conditional expectation} gives \eqref{drift-plus-penalty-bound}.
\end{IEEEproof}
By rearranging the right-hand side of \eqref{drift-plus-penalty-bound}, we obtain
\begin{equation}
    \begin{split}
        &\Xi + \mathbb{E}[H(n)(E^\mathrm{sys}(n)-E_{\mathrm{avg}}) \mid H(n)] \\ &\hspace{1em} -V\,\mathbb{E}[\widetilde{U}(n)\mid H(n)]\\&= \Xi-\mathbb{E}[H(n)E_{\mathrm{avg}}\mid H(n)]\\ &\hspace{1em} +\mathbb{E}[H(n)E^\mathrm{sys}(n)-V\,\widetilde{U}(n)\mid H(n)].
    \end{split}
    \label{rearrange}
\end{equation}

Based on Theorem~\ref{thm:dpp_bound}, the Lyapunov framework transforms the long-term energy-constrained problem into a queue-aware per-slot decision objective. Since the first two terms in \eqref{rearrange} are independent of the current decision variables, minimizing the drift-plus-penalty upper bound is equivalent to minimizing the remaining decision-dependent term. Therefore, the Lyapunov-induced queue-aware per-slot optimization problem is formulated as follows: 
\begin{equation}
\label{P3}
\begin{aligned}
    \mathcal{P}_3: \quad &\max_{\{\alpha(n),e(n),K(n),\gamma(n)\}}V\,\widetilde{U}(n)-H(n)E^\mathrm{sys}(n) \\
    \text{s.t. }\quad & \eqref{P2-alpha}\text{--}\eqref{P2-quality}
\end{aligned}
\end{equation}
The term $V\widetilde{U}(n)$ promotes high inference quality and low system delay, whereas $H(n)E^\mathrm{sys}(n)$ penalizes energy consumption according to the accumulated energy deficit. 
As $H(n)$ increases, the controller places greater emphasis on reducing energy expenditure, thereby promoting stabilization of the virtual queue.
Through this queue-weighted term, the Lyapunov framework recasts the explicit interslot dependence imposed by the long-term average energy constraint \eqref{P2-energy} as the recursively updated queue state $H(n)$.

Although $\mathcal{P}_3$ retains a per-slot objective, the decisions across successive slots remain temporally coupled through both the PT--DT bias dynamics and the virtual energy-deficit queue dynamics. 
Specifically, the current objective depends on the inherited  PT--DT bias bound $\overline{\Delta}(n)$ and energy-deficit queue $H(n)$, which capture the effects of previous decisions on the current inference quality and energy penalty, respectively.
In turn, the current inference reliability and synchronization decision govern the bias in the following slot according to $\overline{\Delta}(n+1)=\bigl(1-\gamma(n)\bigr)\left[F_a\bigl(\eta(n)\bigr)\overline{\Delta}(n)+F_m\bigl(\eta(n)\bigr)\right]$, while the current energy consumption determines $H(n+1)$ through \eqref{energy-deficit-queue}.
In particular, setting $\gamma(n)=1$ resets the bias propagated to subsequent slots. 
Its benefit to inference quality is realized only in subsequent slots, whereas the associated synchronization cost is incurred immediately.
Consequently, a decision based solely on the current objective value of $\mathcal{P}_3$ would not fully capture the delayed quality benefit of synchronization.
We therefore use the objective of $\mathcal{P}_3$ as the instantaneous reward in a sequential policy optimization problem, where the current action influences subsequent rewards through the controlled evolution of $\overline{\Delta}(n)$ and $H(n)$. 

Moreover, even within a single slot, $\mathcal{P}_3$ remains a mixed-integer and non-convex problem. 
The variable $\alpha(n)$ is continuous, whereas $e(n)$, $K(n)$, and $\gamma(n)$ are integer or binary.
Moreover, the inference quality $\widetilde{A}(n)$ is a highly non-convex function of these variables, since the re-ranking score $\Psi^{\star}(n)$ is produced by nested
softmax and sigmoid transformations followed by a maximization over the candidate set, whose membership is itself determined by the integer variables $e(n)$ and $K(n)$.
Furthermore, the system transition dynamics are not known a priori. 
The query embedding depends on the current task semantics and the
semantic-reconstruction outcome, while candidate re-ranking additionally depends on the current DT state representation.
Future task arrivals and sizes are stochastic, and the PT state evolves according to a transition law that is not available a priori.
These difficulties, together with the delayed effect of the synchronization decision, make model-based sequential optimization impractical, and motivate an online model-free control method. 

\subsection{QA-MDP Formulation}
\label{sec:mdp_ppo}
We formulate the sequential decision process induced by $\mathcal{P}_3$ as a QA-MDP. 
The queue-weighted objective in \eqref{P3} constitutes the primary reward term, while the per-slot inference-delay and inference-quality constraints are handled through soft violation penalties during policy learning.
The formulated QA-MDP is characterized by the tuple $\langle\mathcal{S},\mathcal{A},\mathcal{P},\mathcal{R},\varrho\rangle$, where in each time step $n\in\mathcal{T}_g$, the CDT controller observes the state $\boldsymbol s(n)\in\mathcal{S}$, selects an action $\boldsymbol a(n)\in\mathcal{A}$, receives the reward $r(n)=\mathcal{R}(\boldsymbol s(n),\boldsymbol a(n))$, and the system evolves to the next state $\boldsymbol s(n+1)$ with the transition probability $\mathcal{P}(\boldsymbol s(n+1)\mid \boldsymbol s(n),\boldsymbol a(n))$.
The discount factor $\varrho\in(0,1)$ governs the weighting between the immediate and the future rewards.
The definitions of the state space, action space, and reward function are specified as follows.

$\bullet$ \textit{State Space.}
The state represents the system information available to the CDT controller before making the control decision at each time step. 
According to the system dynamics and the virtual energy-deficit queue, the state at global slot $n$ is defined as
\begin{equation}
    \boldsymbol s(n) = [X(n), D(n), \hat y(n), \overline{\Delta}(n), H(n)],
    \label{mdp-state}
\end{equation}
where $X(n)$ denotes the semantic information of the current task, and $D(n)$ is its data size. 
Moreover, $\hat y(n)$ denotes the current DT state representation, $\overline{\Delta}(n)$ is the upper bound on the expected PT--DT bias, and $H(n)$ is the virtual energy-deficit queue defined in \eqref{energy-deficit-queue}.

$\bullet$ \textit{Action Space.}
At each time step $n$, the CDT controller jointly determines the semantic extraction coefficient $\alpha(n)$, retrieval intensity $e(n)$, candidate-set size $K(n)$, and PT--DT synchronization decision $\gamma(n)$.
Accordingly, the action is defined as
\begin{equation}
\boldsymbol a(n)
=\left[\alpha(n),e(n),K(n),\gamma(n)\right].
\label{mdp-action}
\end{equation}
The feasible ranges of these action components are specified in constraints \eqref{P2-alpha}, \eqref{P2-gamma}, and \eqref{P2-K-e}.

$\bullet$ \textit{Reward Function.}
Based on the queue-aware per-slot objective in $\mathcal P_3$, the instantaneous reward under state $\boldsymbol s(n)$ and action $\boldsymbol a(n)$ is defined as
\begin{equation}
\begin{split}
r(n)
&= V\widetilde{U}(n) - H(n)E^{\mathrm{sys}}(n) \\
&\quad - c_{\mathrm{d}}\,
   \mathbf{1}\!\left\{ T^{\mathrm{inf}}(n) > T_{\mathrm{slot}} \right\} \\
&\quad - c_{\mathrm{q}}\,
   \mathbf{1}\!\left\{ \widetilde{A}(n) < A_{\min} \right\},
\end{split}
\label{mdp-reward}
\end{equation}
where $\mathbf{1}\{\cdot\}$ is the indicator function, and $c_{\mathrm{d}}>0$ and $c_{\mathrm{q}}>0$ are the penalty coefficients for violating the inference-delay and inference-quality constraints, respectively. 
Therefore, the virtual energy-deficit queue constructed through Lyapunov optimization is incorporated into both the state and the instantaneous reward, allowing the accumulated energy deficit to guide policy learning toward compliance with the long-term average energy constraint.

\subsection{Factorized Policy Learning}

\begin{figure}[!t]
    \centering
    \includegraphics[width=\linewidth,
    trim=0cm 17.5cm 0cm 1cm,
    clip
    ]{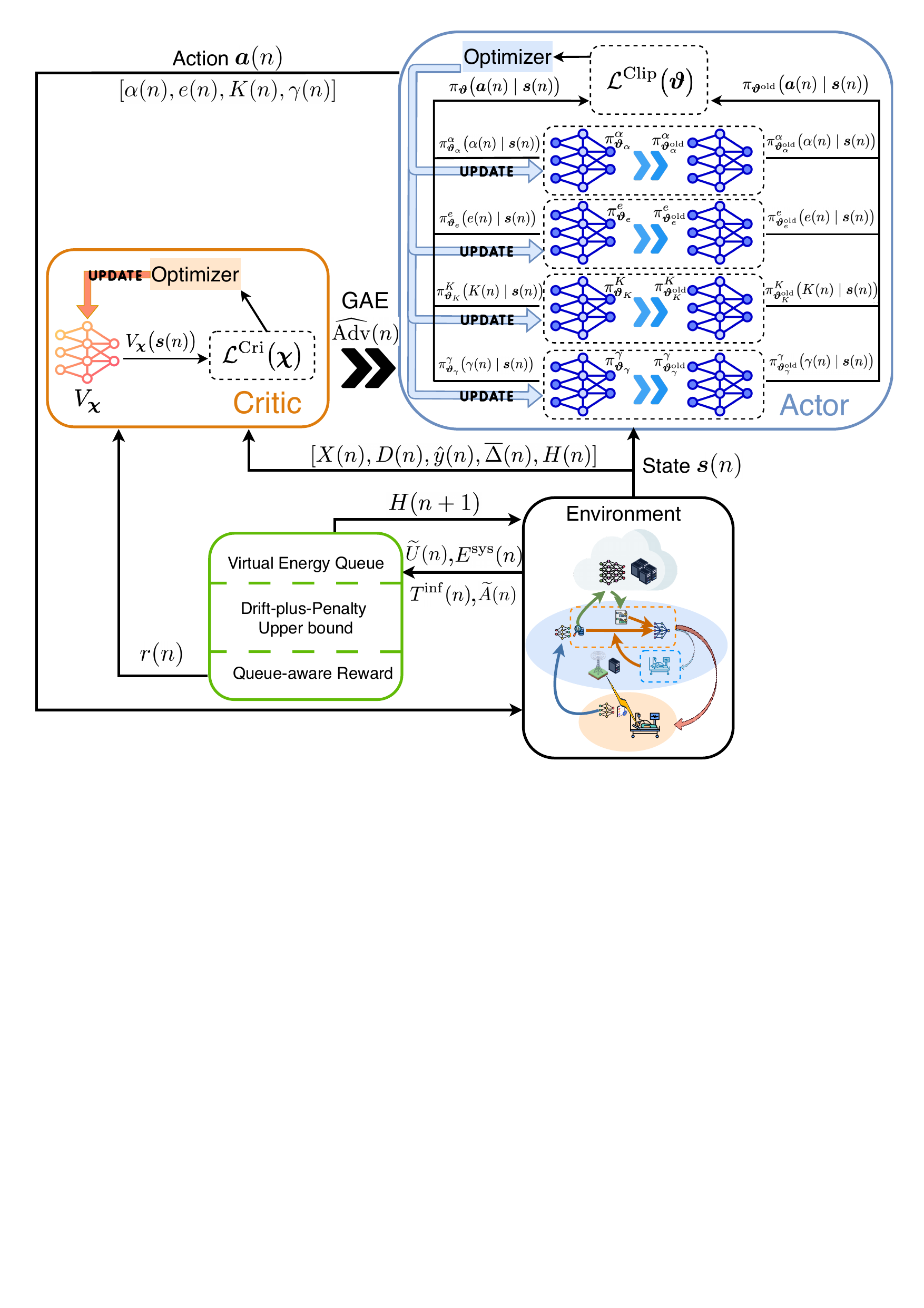}
    \caption{Framework of LGF-PPO algorithm.}
    \label{fig:LGF-PPO}
\end{figure}

From the QA-MDP described above, we observe that the action comprises four heterogeneous components: a continuous semantic extraction coefficient $\alpha(n)$, integer-valued retrieval intensity $e(n)$ and candidate-set size $K(n)$, and a binary synchronization decision $\gamma(n)$.
For implementation, the continuous domain of $\alpha(n)$ is uniformly discretized, yielding a multi-discrete action space.
Directly representing the joint action using a single categorical distribution would require enumerating all combinations of component values, resulting in a policy output dimension that grows multiplicatively with the sizes of the action sets of the individual components.
Inspired by~\cite{tang2020discretizing}, we design a factorized stochastic policy to avoid explicit enumeration of the joint action space.
Specifically, we implement each component policy as a separate subnetwork with its own hidden layers.
Note that the framework in ~\cite{tang2020discretizing} uses shared hidden layers to construct a common feature representation, followed by categorical output heads for individual action dimensions.
Since the four action components control different stages of CDT operation, our design allows each branch to learn a dedicated feature representation and action distribution for the corresponding decision.
Let $\boldsymbol{\vartheta}_{i}$ denote the parameter
vector of component policy $i\in\{\alpha,e,K,\gamma\}$, and let
$\boldsymbol{\vartheta}$ denote the concatenation of the four
parameter vectors.
Conditioned on the current state $\boldsymbol s(n)$, the four action
components are sampled independently from their respective
categorical distributions.
The joint stochastic policy $\pi_{\boldsymbol{\vartheta}}( \boldsymbol a\mid \boldsymbol s)$ therefore factorizes as
\begin{equation}
\pi_{\boldsymbol{\vartheta}}\bigl(\boldsymbol a(n)\mid \boldsymbol s(n)\bigr) = \prod_{i\in\{\alpha,e,K,\gamma\}}\pi_{\boldsymbol{\vartheta}_i}^{i}\bigl(a_i(n)\mid\boldsymbol s(n)\bigr).
\label{ppo-factorizedpolicy}
\end{equation}
Here, $a_i(n)$ denotes action component $i$ of the joint action $\boldsymbol a(n)$.
Let $\mathcal A_i$ denote the candidate set of action component $i$.
This factorization reduces the number of policy outputs from $\prod_i|\mathcal A_i|$ for an enumerated joint-action distribution to $\sum_i|\mathcal A_i|$. 
The candidate sets of $e(n)$ and $K(n)$ are selected such that $\min\mathcal A_e \geq \max\mathcal A_K$, ensuring that every independently sampled pair satisfies $K(n)\leq e(n)$.

The factorized policy is then optimized by proximal policy optimization (PPO)~\cite{DBLP:journals/corr/SchulmanWDRK17}, which supports stable and efficient policy updates without requiring an explicit system transition model.
The four policy branches collectively form the actor, while a common critic, parameterized by $\boldsymbol{\chi}$, estimates the state-value function $V_{\boldsymbol{\chi}}(\boldsymbol s)$.
Although the action components are sampled independently given the current state, their effects on system performance remain coupled.
The four branches are therefore trained jointly using the same surrogate objective and shared advantage estimates obtained from the common critic.
Under the factorization, the joint log-probability is computed as
$\log\pi_{\boldsymbol{\vartheta}}\bigl(\boldsymbol a(n)\mid \boldsymbol s(n)\bigr)=\sum_{i\in\{\alpha,e,K,\gamma\}}\log\pi_{\boldsymbol{\vartheta}_{i}}^{i}\bigl(a_i(n)\mid \boldsymbol s(n)\bigr)$.

The actor parameters are updated using the clipped surrogate objective:
\begin{equation}
\begin{aligned}
\mathcal{L}^{\mathrm{Clip}}\bigl(\boldsymbol{\vartheta}\bigr) ={} &\mathbb E_n\Big[\min\Big(\varpi(n)\widehat{\mathrm{Adv}}(n),\\ &\quad \operatorname{clip}\bigl(\varpi(n),1-\epsilon,1+\epsilon\bigr)\widehat{\mathrm{Adv}}(n)\Big)\Big].
\end{aligned}
\label{ppo-clipped-objective}
\end{equation}
Here, $\epsilon>0$ is a predefined clipping parameter, and
$\varpi(n)={\pi_{\boldsymbol{\vartheta}}\bigl(\boldsymbol a(n)\mid \boldsymbol s(n)\bigr)}/{\pi_{\boldsymbol{\vartheta}^{\mathrm{old}}}\bigl(\boldsymbol a(n)\mid \boldsymbol s(n)\bigr)}$
is the probability ratio between the current and old policies. 
The clipping operation is applied once to this joint ratio rather than separately to the four branch-wise ratios.

Let $\boldsymbol{\chi}^{\mathrm{old}}$ denote the critic parameters used to compute the state-value estimates during rollout collection.
A shared advantage estimate $\widehat{\mathrm{Adv}}(n)$ for the sampled joint action is computed using generalized advantage estimation (GAE)~\cite{schulman2015high}:
\begin{equation}
\begin{aligned}
\widehat{\mathrm{Adv}}(n)
={}&r(n)
+\varrho V_{\boldsymbol{\chi}^{\mathrm{old}}}
\bigl(\boldsymbol s(n+1)\bigr)-V_{\boldsymbol{\chi}^{\mathrm{old}}}\bigl(\boldsymbol s(n)\bigr)\\
&+\varrho\lambda_{\mathrm{GAE}}\,
\widehat{\mathrm{Adv}}(n+1),
\end{aligned}
\label{ppo-gae}
\end{equation}
where $\lambda_{\mathrm{GAE}}$ is the GAE parameter.

The common critic is trained using the GAE-based value target and mean-squared prediction loss:
\begin{subequations}
\label{ppo-critic-update}
\begin{equation}
\widehat V(n)
=
\widehat{\mathrm{Adv}}(n)
+
V_{\boldsymbol{\chi}^{\mathrm{old}}}
\bigl(\boldsymbol s(n)\bigr),
\label{ppo-value-target}
\end{equation}
\begin{equation}
\mathcal L^{\mathrm{Cri}}
\bigl(\boldsymbol{\chi}\bigr)
=
\mathbb E_n\!\left[
\left(
V_{\boldsymbol{\chi}}
\bigl(\boldsymbol s(n)\bigr)
-
\widehat V(n)
\right)^2
\right].
\label{ppo-critic-loss}
\end{equation}
\end{subequations}

In summary, we refer to the above Lyapunov-guided policy learning approach with a factorized policy structure as LGF-PPO, as illustrated in Fig.~\ref{fig:LGF-PPO}. 
The complete training procedure is summarized in Algorithm~\ref{alg:lgf-ppo}.

\begin{algorithm}[t]
\caption{Training Procedure of LGF-PPO}
\label{alg:lgf-ppo}

\KwIn{Discount factor $\varrho$, GAE parameter $\lambda_{\mathrm{GAE}}$, and clipping parameter $\epsilon$}
\KwOut{Learned joint policy $\pi_{\boldsymbol{\vartheta}}$}

Initialize the actor network with parameters
$\boldsymbol{\vartheta}$ and the critic network with parameters
$\boldsymbol{\chi}$\;

\For {each episode}{
    Initialize the system state $\boldsymbol s(0)$\;
    Set
    $\boldsymbol{\vartheta}^{\mathrm{old}}
    \leftarrow
    \boldsymbol{\vartheta}$ and
    $\boldsymbol{\chi}^{\mathrm{old}}
    \leftarrow
    \boldsymbol{\chi}$\;
    \For {$n=0,\ldots, N_{\mathrm{epi}}-1$}{
    Observe the current state $\boldsymbol s(n)$, sample the four action components from their respective policy branches $\pi_{\boldsymbol{\vartheta}_{i}^{\mathrm{old}}}^i$, assemble and execute the joint action $\boldsymbol a(n)$, then receive reward $r(n)$ and observe the next state $\boldsymbol s(n+1)$\;
    Store transition $(\boldsymbol s(n),\boldsymbol a(n),r(n),\boldsymbol s(n+1))$ into a trajectory list\;}
    Compute $\widehat{\mathrm{Adv}}(n)$ backward over the rollout using \eqref{ppo-gae} and construct $\widehat{V}(n)$ using \eqref{ppo-value-target}\;

    \For{each epoch}{
        Randomly partition the trajectory list into mini-batches\;

        Using the joint log-probabilities, compute $\varpi(n)$ and $\mathcal L^{\mathrm{Clip}}$ in \eqref{ppo-clipped-objective}, and update the parameters of all four actor branches by maximizing $\mathcal L^{\mathrm{Clip}}$\;

        Compute $\mathcal L^{\mathrm{Cri}}$ using \eqref{ppo-critic-loss}, and update $\boldsymbol{\chi}$ by minimizing $\mathcal L^{\mathrm{Cri}}$\;
    }
}
\end{algorithm}

The computational complexity of LGF-PPO is dominated by the
four actor subnetworks and the critic network.
For each action branch $i\in\{\alpha,e,K,\gamma\}$, let $Y_i$ denote the number of hidden fully connected layers and $M_{i,j}$ the number of neurons in its $j$-th layer.
The computational complexity of the factorized actor is
$O\left(\sum_{i}\sum_{j=1}^{Y_i+1} M_{i,j-1}M_{i,j}\right)$~\cite{10930784}.
Similarly, denoting the number of hidden fully connected layers in the critic and the number of neurons in its $j$-th layer
by $Y_{\mathrm {Cri}}$ and $M_{\mathrm{Cri},j}$, respectively, its computational complexity is $O\left(\sum_{j=1}^{Y_{\mathrm {Cri}}+1}M_{\mathrm{Cri},j-1}M_{\mathrm{Cri},j}\right).$
By treating the rollout length and mini-batch configuration as fixed training hyperparameters and denoting the total number of PPO optimization epochs throughout training by $N_{\mathrm{epo}}$, the overall training complexity of LGF-PPO is
$O\left(N_{\mathrm{epo}}(\sum_{i}\sum_{j=1}^{Y_i+1} M_{i,j-1}M_{i,j}+\sum_{j=1}^{Y_{\mathrm {Cri}}+1}M_{\mathrm{Cri},j-1}M_{\mathrm{Cri},j})\right)$.

\section{Simulation Results and Performance Analysis}
In this section, we evaluate the proposed task-driven CDT operation mechanism through extensive ablation studies and system-level baseline comparisons.

\subsection{Simulation Settings}
\label{sec:Simulation_Settings}
In the simulations, we consider a CDT system comprising a PT device, a base station co-located with an ES, and a cloud center consisting of multiple cloud servers. 
At the beginning of each time slot, the PT generates a single task whose size is independently sampled from the uniform distribution $\mathcal{U}[1,6]$ Mbit.
For numerical implementation, the continuous semantic extraction coefficient $\alpha(n)\in(0,1]$ is discretized into the finite action set $\{0.1,0.2,\ldots,1.0\}$.
The cloud knowledge base contains $B=1000$ knowledge items. 
Each reconstructed query comprises $n_q=8$ semantic tokens, and the embedding dimension of both the query tokens and knowledge aspects is set to $d=16$. 
The operating frequencies of the PT, ES, and cloud servers are set to $1$ GHz, $20$ GHz, and $80$ GHz, respectively~\cite{11129885}.
The penalty coefficients for delay and inference quality constraint violations are set to $c_d=4$ and $c_q=5$, respectively.
The LGF-PPO algorithm employs a factorized four-branch actor, with each branch comprising two fully connected hidden layers of $128$ neurons.
The critic comprises three fully connected hidden layers with $128$ neurons per layer.
Training is conducted for a total of $1.024\times10^6$ environment steps, corresponding to $1000$ episodes of $1024$ steps each.
The remaining system parameters and LGF-PPO hyperparameters are summarized in Table~\ref{tab:system_settings}.

\begin{table}[!t]
\caption{Simulation Parameters}
\label{tab:system_settings}
\centering
\renewcommand{\arraystretch}{1.2}
\setlength{\tabcolsep}{5pt}
\footnotesize
\begin{tabular}{
p{0.60\columnwidth}|
p{0.27\columnwidth}
}
\toprule
\textbf{Parameter}
& \textbf{Value} \\
\midrule
PT--DT synchronization payload $D_{\mathcal I,\mathcal E}$
& $30$ Mbit \\
Average payload size of a knowledge item $\bar{s}$
& $1$ Mbit \\
PT-to-ES uplink bandwidth $W_{\mathcal I,\mathcal E}$
& $1$ MHz~\cite{10579915}\\
Cloud-to-edge transmission rate $r_{\mathcal C,\mathcal E}$
& $50$ Mbit/s~\cite{10818705} \\
PT and cloud transmission powers $p_{\mathcal I},p_{\mathcal C}$
& $1$ W, $10$ W~\cite{10579915,11397838} \\
Each time slot duration $T_{\mathrm{slot}}$ 
& $9$ s \\
Minimum inference quality requirement $A_{\min}$ 
& $0.60$ \\
Lyapunov control parameter $V$
& $12$ \\
Discount factor $\varrho$
& $0.99$~\cite{11361155} \\
Learning rate 
& $3\times10^{-4}$ \\
Number of PPO update epochs
& $10$ \\
Clipping Parameter $\epsilon$
& $0.20$ \\
GAE parameter $\lambda_{\mathrm{GAE}}$
&$0.95$ \\
Random seeds 
& $10$ \\
\bottomrule
\end{tabular}
\end{table}

To assess the effectiveness of the proposed task-driven CDT operation mechanism, we conduct four action-level ablation studies and compare it with three system-level baselines.
Unless otherwise specified, all methods are evaluated in the same end--edge--cloud environment using the identical simulation parameters.
For each episode, all reported metrics are computed by averaging their respective per-step values over all decision steps.
All methods without the ``Unconstrained"  label use the default resource configuration.
The variants labeled ``Unconstrained" retain their respective task-processing and synchronization rules but use the same relaxed delay and energy budgets, under which the corresponding constraints become nonbinding.

The ablation studies report the average inference-quality lower bound and average total system delay, calculated from \eqref{lower bound inference quality} and \eqref{total system delay}, respectively.
For each action-level ablation setting, we replace the decision rule for one action component and retrain the remaining three policy branches to adaptively select their action components based on the system state.
The four groups of ablation settings are defined as follows:
\begin{itemize}
    \item \emph{Synchronization ablation baselines:} 
    Random-Sync applies a state-independent synchronization rule whose triggering probability is calibrated to the empirical synchronization rate of the Proposed CDT.
    It therefore matches the expected synchronization frequency of the Proposed CDT while removing the state--action dependence.
    Always-Sync and Always-Sync (Unconstrained) both perform direct PT--DT synchronization after every task.

    \item \emph{Semantic-extraction ablation baselines:} 
    Random-$\alpha$ samples $\alpha$ from its empirical marginal distribution under the Proposed CDT independently of the system state. 
    The fixed baselines set $\alpha$ to $0.6$, $0.8$, or $1.0$.

    \item \emph{ANN-retrieval ablation baselines:} 
    Random-$e$ samples the retrieval intensity from its empirical marginal distribution under the Proposed CDT without conditioning on the system state.
    The fixed baselines use $e\in\{10,14,18,22\}$.

    \item \emph{Candidate-set ablation baselines:} 
    Random-$K$ samples the candidate-set size from its empirical marginal distribution under the Proposed CDT independently of the system state. 
    The fixed baselines use $K\in\{1,3,6\}$.
\end{itemize}

For the system-level performance comparison, we consider the following three baselines:
\begin{itemize}
    \item \emph{RT-DT:}
    This baseline represents a real-time DT system that uses the same retrieval model as the Proposed CDT and performs direct PT--DT synchronization after every task.

    \item \emph{RT-HDT-Global:}
    This baseline performs exhaustive retrieval over the complete knowledge base and direct PT--DT synchronization after every task~\cite{11129865}.

    \item \emph{AdaSync-HDT-Global:}
    This baseline retains exhaustive retrieval but adopts the same hybrid DT update mechanism as the Proposed CDT.
\end{itemize}
We additionally include RT-DT (Unconstrained), RT-HDT-Global (Unconstrained), and AdaSync-HDT-Global (Unconstrained) as resource-relaxed reference variants.
In addition to the average inference-quality lower bound and average total system delay, the system-level comparison reports the average reward and the delay- and quality-constraint violation rates.
The violation rates are calculated as the fractions of decision steps in which the corresponding constraints are violated.
Each method is evaluated using its final learned policy over $100$ independent evaluation episodes of $1024$ decision steps each, with the same task realizations used across methods.
All metrics reported in Table~\ref{tab:system_level_comparison} are averaged over these evaluation episodes.

\subsection{Ablation Studies}
\begin{figure}[!t]
    \centering
    \captionsetup[subfloat]{captionskip=1pt}
    \subfloat[]{%
        \includegraphics[
        width=0.48\columnwidth,
        trim={2mm 2.5mm 2mm 0.6mm},
        clip]{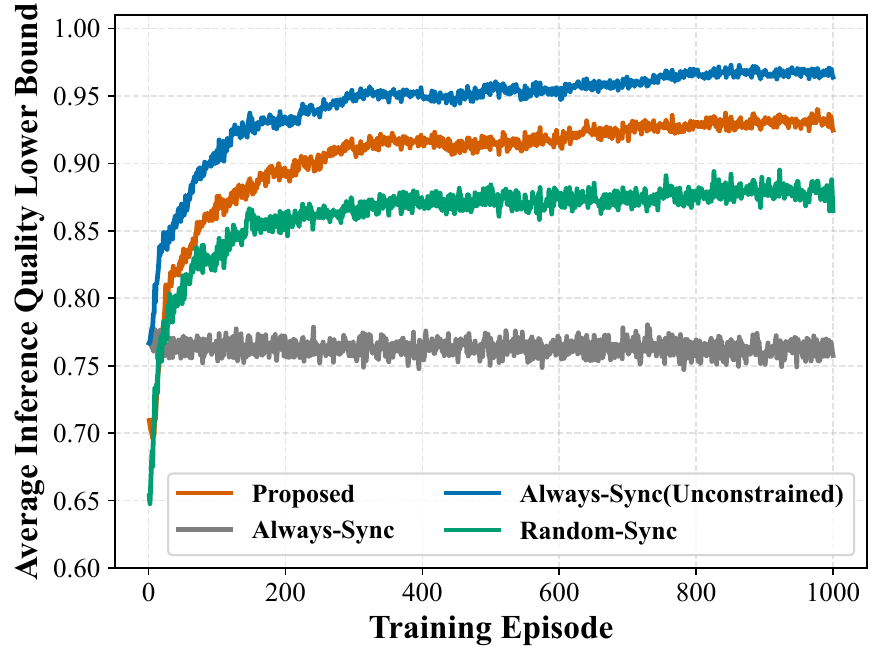}
        \label{fig:sync_quality}}
    \hfill
    \subfloat[]{%
        \includegraphics[width=0.48\columnwidth,
        trim={2mm 2.5mm 2mm 0.6mm},
        clip]{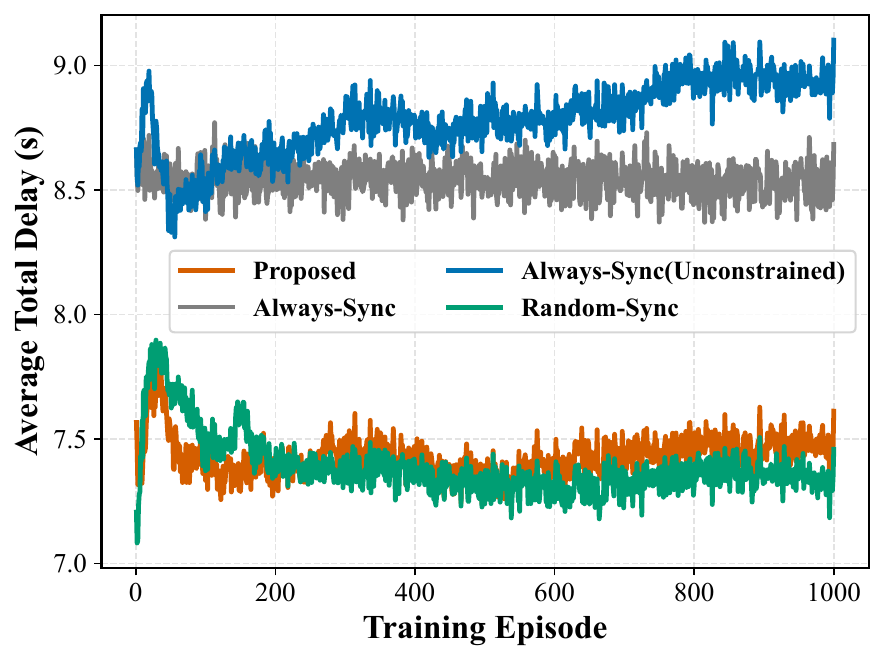}
        \label{fig:sync_delay}}
    \caption{Convergence comparison for the synchronization ablation: (a) Average Inference Quality Lower Bound; (b) Average Total Delay.}
    \label{fig:sync_ablation}
\end{figure}

For the synchronization ablation in Fig.~\ref{fig:sync_ablation}, 
Always-Sync exhibits nearly stationary curves of the inference-quality lower bound and total system delay under the default resource configuration.
Direct PT--DT synchronization after every task incurs synchronization energy consumption, creating persistent energy deficits and large queue-weighted penalties that can hinder learning of the remaining action components $(\alpha,e,K)$.
Relaxing the budgets alleviates this limitation, allowing Always-Sync (Unconstrained) to learn stable action preferences and achieve the highest inference-quality lower bound.
However, the learned task-processing decisions prioritize inference quality at the cost of increased processing delay, which adds to the unchanged per-task synchronization delay and results in the highest total system delay.
Compared with Proposed CDT, Always-Sync (Unconstrained) achieves an approximately $3.9\%$ higher inference-quality lower bound but incurs a $19.5\%$ higher total system delay.
Despite matching the expected synchronization frequency of the Proposed CDT, Random-Sync attains an inference-quality lower bound approximately $5.6\%$ lower at a comparable delay.
This comparison highlights the importance of state-dependent synchronization timing rather than simply increasing or matching the average synchronization frequency.

\begin{figure}[!t]
    \centering
    \captionsetup[subfloat]{captionskip=1pt}
    \subfloat[]{%
        \includegraphics[
        width=0.485\columnwidth,
        trim={2mm 2.8mm 2mm 0.6mm},
        clip]{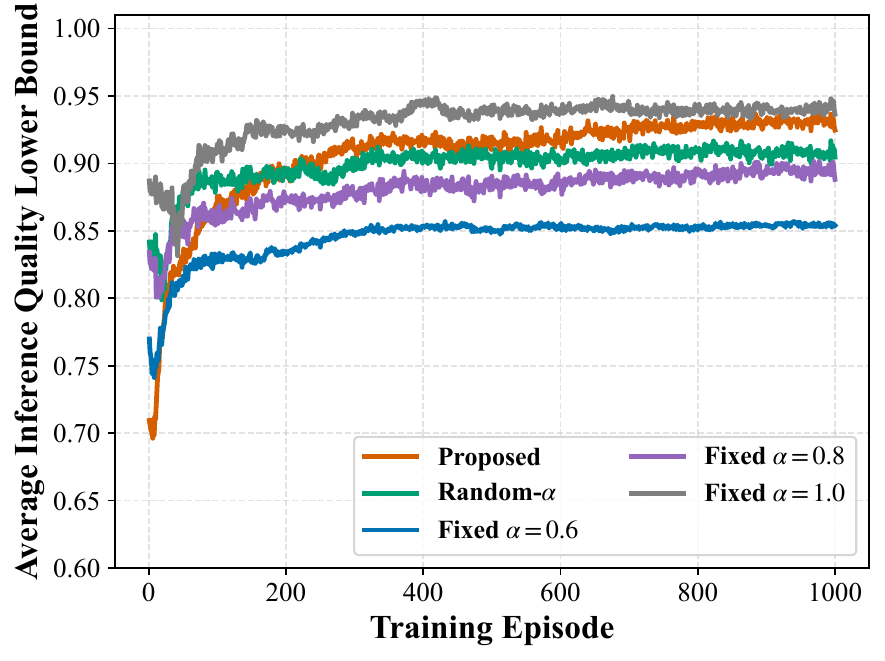}
        \label{fig:alpha_quality}}
    \hfill
    \subfloat[]{%
        \includegraphics[width=0.485\columnwidth,
        trim={2mm 2.8mm 2mm 0.6mm},
        clip]{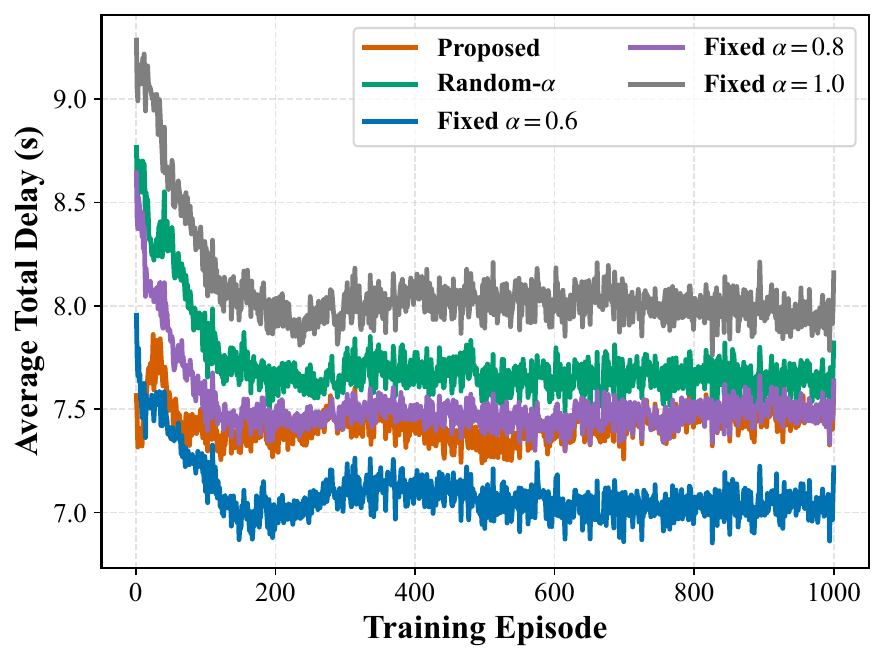}
        \label{fig:alpha_delay}}
    \caption{Convergence comparison for the semantic extraction coefficient ablation: (a) Average Inference Quality Lower Bound; (b) Average Total Delay.}
    \label{fig:alpha_ablation}
\end{figure}
The semantic-extraction ablation in Fig.~\ref{fig:alpha_ablation} illustrates the quality--delay tradeoff associated with varying the semantic extraction coefficient.
Among the fixed-$\alpha$ baselines, the inference-quality lower bound improves as $\alpha$ increases, but at the cost of a longer total system delay.
A larger $\alpha$ retains more semantic information relevant to the task but increases the transmitted payload and its associated communication cost.
Compared with fixed $\alpha=1.0$, the Proposed CDT reduces the total system delay by approximately $6.0\%$ with only a marginal reduction in the inference-quality lower bound.
Random-$\alpha$ yields both lower quality and higher delay despite matching the empirical marginal distribution of $\alpha$ under the Proposed CDT.
These results show that the Proposed CDT benefits from adaptively controlling the semantic extraction coefficient based on current task and system conditions rather than using a fixed or state-independent extraction rule.

\begin{figure}[!t]
    \centering
    \captionsetup[subfloat]{captionskip=1pt}
    \subfloat[]{%
        \includegraphics[
        width=0.485\columnwidth,
        trim={2mm 2.8mm 2mm 0.6mm},
        clip]{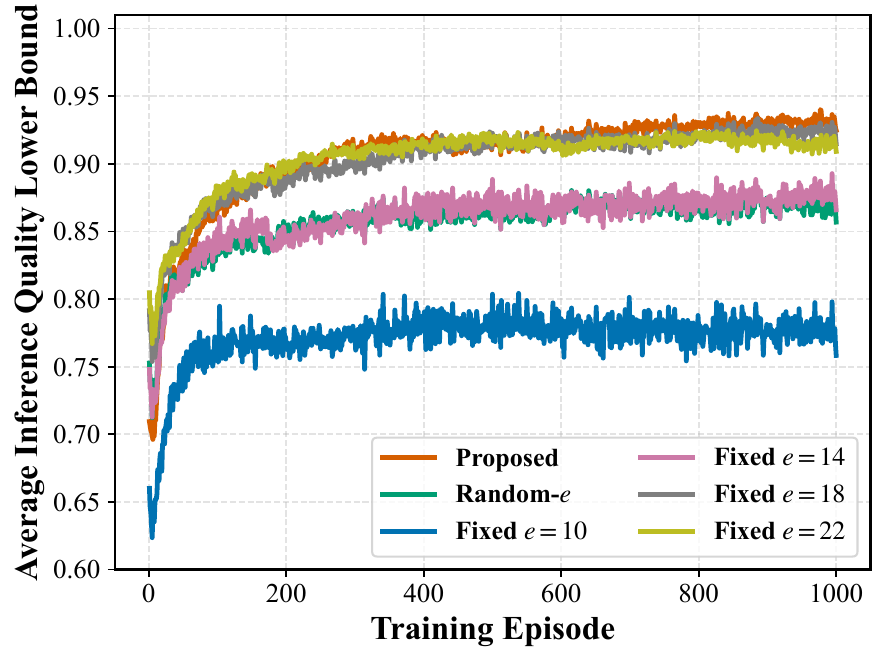}
        \label{fig:e_quality}}
    \hfill
    \subfloat[]{%
        \includegraphics[width=0.485\columnwidth,
        trim={2mm 2.8mm 2mm 0.6mm},
        clip]{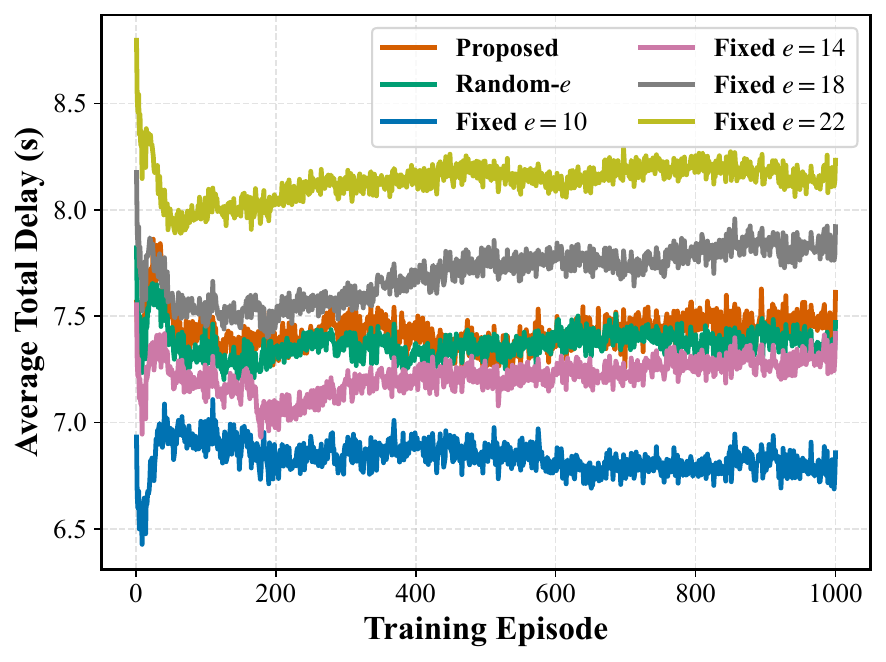}
        \label{fig:e_delay}}
    \caption{Convergence comparison for the ANN retrieval intensity ablation: (a) Average Inference Quality Lower Bound; (b) Average Total Delay.}
    \label{fig:e_ablation}
\end{figure}
The ANN-retrieval ablation in Fig.~\ref{fig:e_ablation} shows diminishing quality gains from increasing the retrieval intensity, whereas the retrieval overhead continues to grow.
The Proposed CDT achieves the highest inference-quality lower bound, exceeding those of fixed $e=10$ and fixed $e=14$ by approximately $19.9\%$ and $6.4\%$, respectively, while incurring a lower total system delay than large fixed-$e$ settings.
A small $e$ restricts the ANN search breadth and may exclude relevant items from the candidate pool passed to subsequent Top-$K$ selection and DT-aware candidate re-ranking.
As $e$ increases, the quality gain from broader exploration approaches saturation, whereas further ANN exploration increases retrieval workload and delay.
The Proposed CDT improves the inference-quality lower bound by approximately $7.2\%$ over Random-$e$ at a comparable total system delay.
The Proposed CDT therefore achieves a more favorable quality--delay tradeoff by adapting the retrieval intensity to the current task and system state.

\begin{figure}[!t]
    \centering
    \captionsetup[subfloat]{captionskip=1pt}
    \subfloat[]{%
        \includegraphics[
        width=0.485\columnwidth,
        trim={2mm 2.8mm 2mm 0.6mm},
        clip]{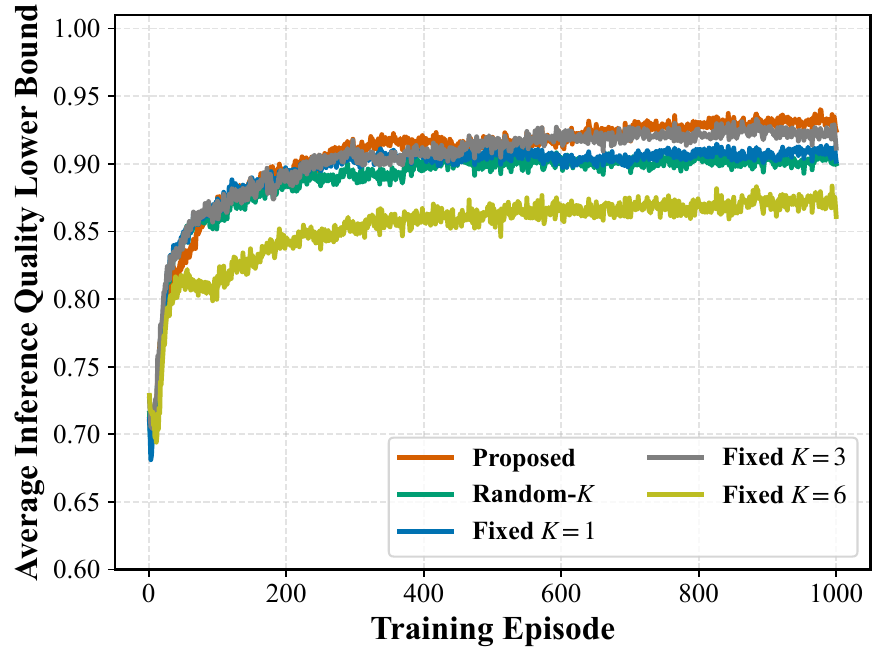}
        \label{fig:k_quality}}
    \hfill
    \subfloat[]{%
        \includegraphics[width=0.485\columnwidth,
        trim={2mm 2.8mm 2mm 0.6mm},
        clip]{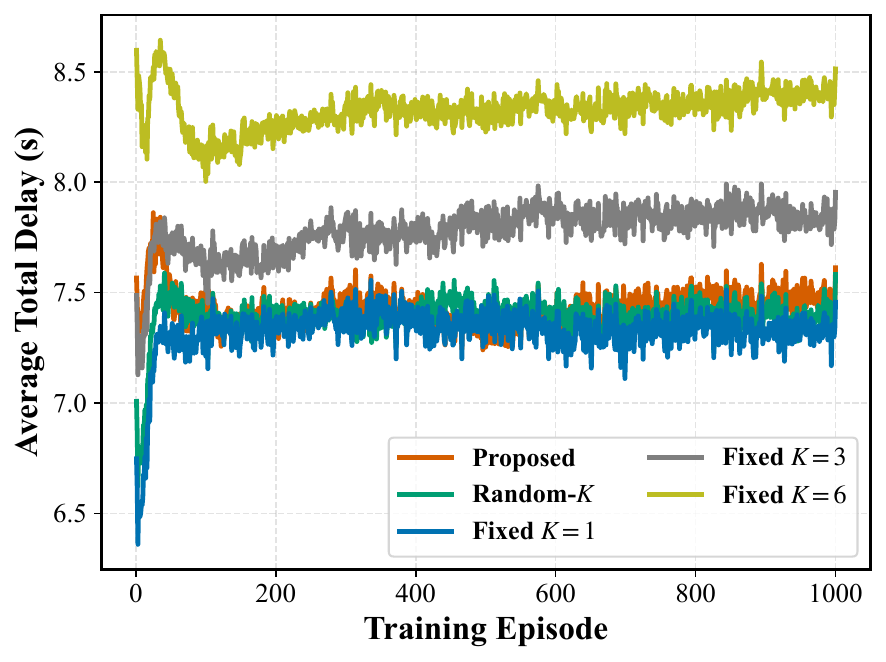}
        \label{fig:k_delay}}
    \caption{Convergence comparison for the candidate-set size ablation: (a) Average Inference Quality Lower Bound; (b) Average Total Delay.}
    \label{fig:k_ablation}
\end{figure}
The candidate-set ablation in Fig.~\ref{fig:k_ablation} shows that, among the fixed-$K$ baselines, the inference-quality lower bound first increases and then decreases as $K$ increases.
Fixed $K=3$ achieves the highest inference-quality lower bound among the fixed baselines, while the Proposed CDT attains a comparable bound with approximately $4.7\%$ less total system delay.
Compared with fixed $K=6$, the Proposed CDT improves the inference-quality lower bound by $6.8\%$ and reduces the total system delay by $11.0\%$.
Fixed $K=1$ and Random-$K$ yield lower inference-quality lower bounds at comparable total system delays.
The quality differences across candidate-set configurations are generally smaller than those observed in the preceding ablations.
While $\gamma$, $\alpha$, and $e$ affect PT--DT bias, semantic reconstruction accuracy, and retrieval recall, respectively, $K$ determines how many retrieved candidates enter DT-aware re-ranking.
When a relatively small candidate set already contains a candidate that is highly compatible with the current DT state, further increasing $K$ may provide only limited additional quality gains from re-ranking.
Nevertheless, a small $K$ may prematurely discard useful candidates before DT-aware re-ranking, whereas a large $K$ increases candidate downloading and re-ranking overhead for each task.
Under fixed $K=6$, this persistent overhead encourages the remaining jointly optimized action components to adopt more resource-conservative settings, contributing to the observed quality degradation.
The Proposed CDT therefore benefits from adapting the candidate-set size to current task and system conditions to reduce premature candidate elimination while limiting unnecessary downloading and re-ranking overhead.

\begin{table}[!t]
\caption{System-Level Average Evaluation Performance}
\label{tab:system_level_comparison}
\centering
\renewcommand{\arraystretch}{1.2}
\setlength{\tabcolsep}{2pt}
\footnotesize
\resizebox{\columnwidth}{!}{%
\begin{tabular}{
L{0.29\columnwidth}|
C{0.19\columnwidth}
C{0.19\columnwidth}
C{0.13\columnwidth}
C{0.21\columnwidth}
C{0.24\columnwidth}
}
\toprule
\multirow{2}{*}{\textbf{Method}}
& \textbf{Evaluation}
& \textbf{Quality}
& \textbf{Total}
& \textbf{Inference}
& \textbf{Inference} \\[-0.3ex]

& \textbf{Reward}
& \textbf{Lower Bound}
& \textbf{Delay (s)}
& \textbf{Delay Violation}
& \textbf{Quality Violation} \\

\midrule

\multicolumn{6}{l}{\textit{Default resource configuration}} \\
\cmidrule{1-6}
Proposed CDT
& \textbf{6.480}
& \textbf{0.931}
& \textbf{7.476}
& \textbf{0.527\%}
& \textbf{0.007\%} \\
\cmidrule{1-6}
RT-DT
& $-1224.371$
& 0.762
& 8.528
& 12.874\%
& 19.189\% \\
\cmidrule{1-6}
RT-HDT-Global
& $-10584.379$
& 0.838
& 14.976
& 100\%
& 10.046\% \\
\cmidrule{1-6}
AdaSync-HDT-Global
& $-6158.001$
& 0.803
& 13.922
& 100\%
& 12.187\% \\
\midrule
\multicolumn{6}{l}{\textit{Relaxed resource configuration}} \\
\cmidrule{1-6}
RT-DT (Unconstrained)
& 6.236
& 0.967
& 8.933
& 0\%
& 0\% \\
\cmidrule{1-6}
RT-HDT-Global (Unconstrained)
& 2.051
& 0.996
& 16.505
& 0\%
& 0\% \\
\cmidrule{1-6}
AdaSync-HDT-Global (Unconstrained)
& 2.883
& 0.977
& 14.734
& 0\%
& 0.005\% \\
\bottomrule
\end{tabular}%
}
\end{table}

\subsection{System-Level Performance Comparison}
Table~\ref{tab:system_level_comparison} compares the system-level performance of the learned policies across the different architectures.
The Proposed CDT achieves a more favorable quality--delay tradeoff than all three baselines under the default resource configuration, together with a higher evaluation reward and lower constraint-violation rates.
Per-task synchronization creates persistent overhead in RT-DT and RT-HDT-Global, while exhaustive retrieval adds substantial processing costs in both HDT-Global baselines.
These costs increase the queue-weighted energy penalties and contribute to their negative evaluation rewards.
Although AdaSync-HDT-Global reduces the synchronization burden, exhaustive retrieval remains a bottleneck, and both HDT-Global baselines exhibit an inference-delay violation rate of $100\%$.
The resource-relaxed variants provide reference quality levels under larger delay and energy budgets.
The Proposed CDT attains $93.5\%$--$96.3\%$ of their inference-quality lower bounds while reducing the total system delay by $16.3\%$--$54.7\%$.
This comparison shows that the hybrid DT update mechanism and adaptive candidate-based ANN retrieval allow the Proposed CDT to approach the resource-relaxed quality levels without incurring the persistent synchronization and exhaustive retrieval overheads of the DT/HDT baselines.

\section{Conclusions}
This paper developed a task-driven CDT operation mechanism for jointly controlling task processing and PT--DT synchronization to optimize inference quality and system delay under a long-term average energy constraint in dynamic end--edge--cloud environments.
The mechanism adopts hybrid DT updating that combines task-driven updates with intermittent direct PT--DT synchronization to balance synchronization overhead and PT--DT bias accumulation, while integrating semantic communication, cloud knowledge retrieval, and DT-aware candidate re-ranking.
We further established a reliability-driven PT--DT bias evolution model and used the resulting bias bound to formulate a conservative bias-aware inference quality surrogate.
We formulated the resulting sequential control problem as a QA-MDP and developed LGF-PPO to maximize the inference quality lower bound while minimizing system delay under the long-term energy constraint.
The simulation results demonstrated the effectiveness of the proposed mechanism and highlighted the advantages of combining hybrid DT updates with adaptive ANN retrieval.
Future work will investigate the joint optimization of task processing and synchronization under dynamically evolving task requirements and resource availability, with particular emphasis on adapting CDT operation to changing system conditions.

\bibliographystyle{ieeetr}
\bibliography{References}

\end{document}